\documentclass[10pt,twocolumn,letterpaper]{article}
\ifdefined\pdfminorversion\pdfminorversion=7\fi
\usepackage[pagenumbers]{cvpr}
\usepackage{amsfonts,bm,capt-of,multirow,url,needspace,placeins}
\definecolor{linkblue}{rgb}{0.21,0.49,0.74}
\usepackage[breaklinks,colorlinks,allcolors=linkblue]{hyperref}
\hypersetup{
  pdftitle={Constellation Shaping for Continuous Reconstruction: A Paradigm for Vector-Quantized JSCC},
  pdfauthor={Tianyi Xu, Jialing Zhao, Longying Hong, Fu Zou, Jialiang Wu, Mingming Ma, Yi Niu},
  pdfsubject={Vector-quantized joint source-channel coding for image transmission}
}
\renewcommand{\eqref}[1]{\textup{(\ref{#1})}}
\makeatletter
\let\fullsection\cvprsection
\let\fullsubsection\cvprsubsection
\let\fullparagraph\paragraph
\patchcmd{\paragraph}{3.25ex \@plus1ex \@minus.2ex}{2.45ex \@plus1ex \@minus.2ex}{}{}
\patchcmd{\cvprsubsection}{-8pt plus -2pt minus -2pt}{-6pt plus -2pt minus -2pt}{}{}
\patchcmd{\cvprsubsection}{5pt}{4pt}{}{}
\patchcmd{\cvprsection}{-10pt plus -2pt minus -2pt}{-9pt plus -2pt minus -2pt}{}{}
\patchcmd{\cvprsection}{7pt}{6pt}{}{}
\patchcmd{\@maketitle}{.375in}{.17in}{}{}
\patchcmd{\@maketitle}{24pt}{13pt}{}{}
\patchcmd{\@maketitle}{12pt}{5pt}{}{}
\makeatother
\title{Constellation Shaping for Continuous Reconstruction:\\A Paradigm for Vector-Quantized JSCC}
\author{\fontsize{10.95}{13.6}\selectfont Tianyi Xu \enspace Jialing Zhao \enspace Longying Hong \enspace Fu Zou \enspace Jialiang Wu \enspace Mingming Ma \enspace Yi Niu\raisebox{.55ex}{\scriptsize\textdagger}\\[5pt]
\normalsize Xidian University \hspace{1.5em} \small \raisebox{.55ex}{\scriptsize\textdagger}\,Corresponding author\\[3pt]
\normalsize\urlstyle{sf}\hypersetup{urlcolor=linkblue!78!black}\url{https://github.com/TianyiXuQK/AsymVQ-JSCC}}
\date{}

\begin{document}
\hfuzz=0.5pt\vfuzz=0.5pt
\raggedbottom
\maketitle
\setlength{\abovedisplayskip}{8pt plus 2pt minus 2pt}
\setlength{\belowdisplayskip}{8pt plus 2pt minus 2pt}
\setlength{\abovedisplayshortskip}{4pt plus 2pt minus 1pt}
\begin{abstract}
Vector-quantized (VQ) image codecs compress visual features into a compact discrete vocabulary, offering a far more efficient digital interface than continuous DeepJSCC or correlation-blind uniform scalar quantization. However, adapting VQ codecs to wireless channels faces two fundamental hurdles: existing VQ transmission methods rely on condition-specific designs that degrade under deployment mismatch, while conventional recover-then-reconstruct pipelines discard observation detail through hard symbol lookup over source-agnostic constellations. To bridge compression and communication, we introduce \textbf{AsymVQ-JSCC}, a lightweight plug-in interface built on an asymmetric principle: \emph{discrete transmission, continuous reconstruction}. Grounded in an affine risk decomposition that quantifies the error penalty of discrete codeword constraints, our interface wraps the physical channel with two lightweight linear modules. Specifically, a source-aware mapper aligns constellation geometry with semantic similarity, whereas a continuous receiver lifts noisy I/Q observations directly into the spatial decoder's latent space to avoid abrupt boundary-crossing artifacts. Crucially, AsymVQ-JSCC operates with a single fixed model per rate across diverse SNRs and fading channels without transmitter reconfiguration, while plugging seamlessly into both single-scale and multi-stream VQ codecs, including EF-LIC. With the same backbone on Tecnick at 10~dB AWGN, AsymVQ-JSCC reduces LPIPS and DISTS by 58.3\% and 43.1\% versus CAVQ. Across four benchmarks, it lowers LPIPS relative to adaptive digital links under AWGN and Rayleigh fading.
\end{abstract}

\section{Introduction}

Deep joint source-channel coding (DeepJSCC) achieves graceful quality degradation over noisy wireless links by jointly learning feature extraction and image reconstruction~\cite{bourtsoulatze2019deep,yang2024swinjscc}.
However, DeepJSCC-style methods output continuous real-valued features that cannot be directly transmitted over modern digital communication systems.
To comply with finite modulation alphabets, prior digital semantic communication mostly relies on predefined uniform scalar quantization (SQ), which rounds feature coordinates independently and thus cannot exploit inter-feature correlation or adapt to the non-uniform feature distribution.
While finite-alphabet JSCC methods instead learn constellation-constrained or probabilistic mappings from scratch~\cite{tung2022deepjscc,bo2024joint}, neural image compression already offers a richer discrete foundation through vector quantization (VQ)~\cite{van2017neural,esser2021taming,cao2026eflic,jiang2026rdvq}.
By grouping correlated feature patterns into a learned vocabulary, VQ provides far more efficient finite-bit representations than SQ.
Despite this potential, existing VQ-based communication methods~\cite{hu2023robust,meng2025channel,shin2025esc} are trained or configured for a specific transmit power, modulation format, or channel condition, degrading severely under deployment mismatch.
Moreover, conventional recover-then-reconstruct (RTR) pipelines lock transmission and decoding to hard symbol lookup, leaving VQ codecs fragile under varying wireless noise.

\begin{figure*}[t]
	\centering
	\includegraphics[width=\linewidth]{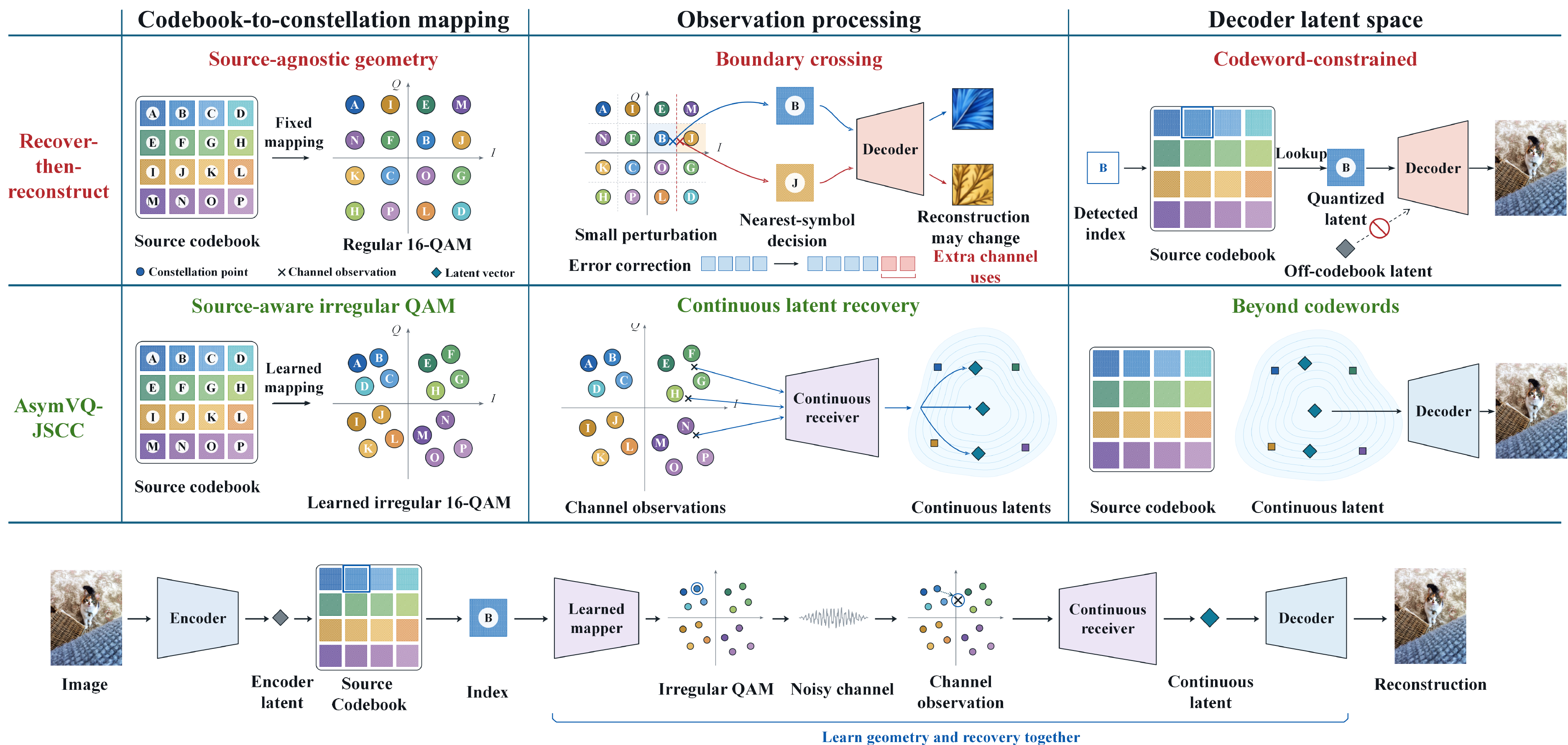}
	\par\vspace{-3pt}
 \caption{\textbf{VQ transmission and reconstruction interfaces.} The three columns contrast physical geometry, observation processing, and decoder inputs. RTR combines regular QAM with hard detection and source-codeword lookup; AsymVQ-JSCC learns source-aware geometry and continuous latent estimates. Circles represent constellation points, crosses channel observations, and diamonds latent vectors; matching colors and letters identify codeword--symbol pairs. The bottom row shows the complete interface.}
	\label{fig:paradigm_comparison}
\vspace{-4pt}
\end{figure*}

We propose \textbf{AsymVQ-JSCC} to bridge compression and communication: an ultra-lightweight \emph{plug-in interface} built on an asymmetric principle---\emph{discrete transmission, continuous reconstruction} (Figure~\ref{fig:paradigm_comparison}).
Rather than introducing heavy auxiliary networks or storing condition-specific checkpoints, our interface wraps the physical channel using only two shared token-wise linear projections ($2\times d$ at the transmitter and $d\times 2$ at the receiver), operating with one fixed model per rate across SNRs and fading channels.
We make VQ image codecs wireless-ready by answering three core questions.

\textbf{How to map a compression vocabulary onto channel symbols without semantic mismatch?}
Standard RTR interfaces assign codebook indices to a regular QAM grid, often placing visually unrelated codewords in adjacent decision regions regardless of reconstruction costs (Figure~\ref{fig:paradigm_comparison}, left), while channel-aware VQ~\cite{meng2025channel,shin2025esc} remains tied to fixed grids or condition-specific plans.
We instead employ a shared, source-aware affine mapper that projects codebook embeddings onto a power-constrained irregular constellation aligned with semantic similarity.

\textbf{How to prevent abrupt visual degradation when noise blurs symbol boundaries?}
Hard detection collapses observations of varying confidence into one index, so slight noise across a decision boundary triggers abrupt visual artifacts (Figure~\ref{fig:paradigm_comparison}, middle).
Through an affine conditional risk decomposition (Proposition~1), we prove that restricting receiver estimates to discrete source codewords incurs an avoidable error penalty under channel ambiguity.
Guided by this principle, our continuous affine receiver bypasses codeword lookup (Figure~\ref{fig:paradigm_comparison}, right) and lifts noisy I/Q observations directly into the spatial decoder's latent space.
On Tecnick100 at 10\,dB AWGN, combining source-aware geometry with continuous reception reduces AlexNet-LPIPS by 58.3\% and DISTS by 43.1\% over CAVQ~\cite{meng2025channel}, preserving crisp lettering and delicate natural textures to the naked eye without patchy codeword-flip artifacts (Figure~\ref{fig:controlled_qualitative} and supplement).

\Needspace{3\baselineskip}
\textbf{How to generalize one lightweight interface across dynamic channels and modern VQ codecs?}
Maintaining separate checkpoints across SNRs imposes heavy memory overhead, while modern VQ codecs organize latents into grouped or residual token streams beyond a flat grid~\cite{lee2022autoregressive,cao2026eflic,jiang2026rdvq}.
By pairing clean and noisy reconstruction views during joint training and acting strictly at the codebook-to-latent boundary, AsymVQ-JSCC freezes its vocabulary, constellation, and linear interface at inference, supporting 0--20\,dB AWGN and Rayleigh fading without SNR feedback.
Because internal token assembly remains untouched, the same lightweight interface plugs seamlessly into grouped and residual codecs such as EF-LIC~\cite{cao2026eflic} and RDVQ~\cite{jiang2026rdvq}, avoiding the cliff effect of LDPC-coded links and raising frozen-source PSNR by up to 6.23\,dB over regular-QAM lookup.

Together, these designs establish a sub-millisecond plug-in bridge for VQ codecs, delivering robust perceptual quality across bitrates and fading channels.

\begin{figure*}[t]
	\centering
	\includegraphics[width=\linewidth]{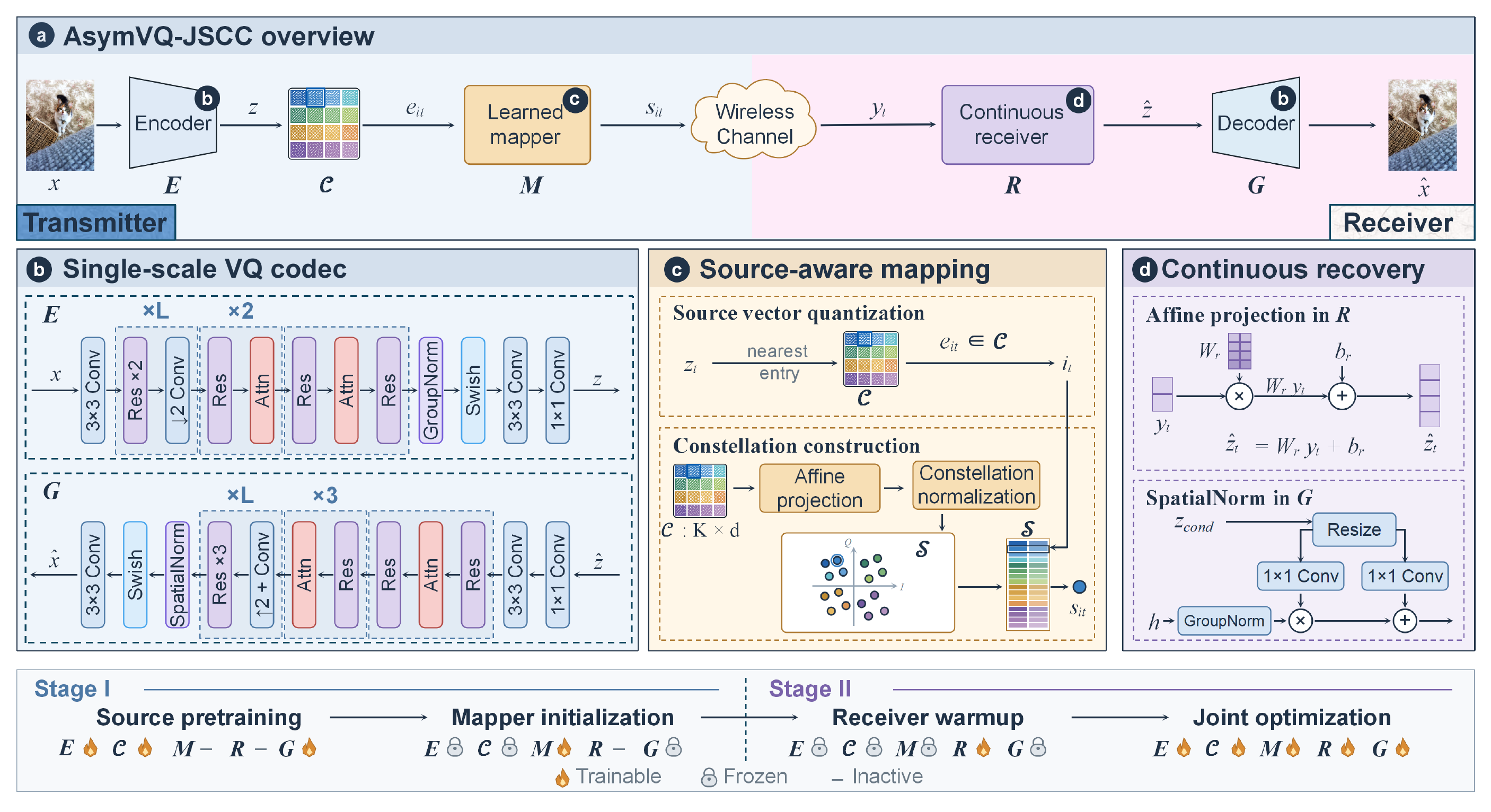}
	\par\vspace{-3pt}
 \caption{\textbf{Discrete transmission with continuous reconstruction.}
		Source quantization selects a codeword and physical symbol. A shared affine receiver maps noisy I/Q to features for the nonlinear spatial decoder. The lower row shows geometry initialization and joint image training. Res and Attn denote residual and attention blocks; $L=\log_2 f$ counts resolution changes. In SpatialNorm, $\mathbf{z}_{\mathrm{cond}}$ is the conditioning latent supplied by the receiver and $\mathbf{h}$ denotes intermediate decoder features.}
	\label{fig:method_architecture}
\vspace{-4pt}
\end{figure*}

\section{Related Work}

\paragraph{Learned and finite-alphabet image communication.}
DeepJSCC jointly optimizes continuous channel symbols and neural image reconstruction for graceful degradation under wireless noise~\citep{bourtsoulatze2019deep}, with extensions incorporating feedback, bandwidth agility, nonlinear transforms, channel-conditioned backbones, and generative priors~\citep{kurka2020deepjscc,kurka2021bandwidth,dai2022nonlinear,yang2024swinjscc,yang2025diffusion,zhang2025semantics}. Because continuous real-valued outputs cannot be transmitted directly over standardized digital hardware---and uniform scalar quantization ignores inter-feature correlations and non-uniform latent distributions---finite-alphabet schemes introduce constellation-constrained quantization~\citep{tung2022deepjscc}, probabilistic coding--modulation~\citep{bo2024joint}, learned constellation shaping~\citep{wang2022constellation}, and adaptive digital splits~\citep{guo2024digital,huang2025d2}. However, these frameworks train bespoke end-to-end transceivers from scratch, rather than providing a lightweight plug-in interface that adapts off-the-shelf discrete compression codecs to noisy channels.

\paragraph{From VQ compression codecs to noisy channels.}
VQ-VAE and adversarially trained VQ codecs compress correlated visual features into learned discrete vocabularies decoded by expressive spatial networks~\citep{van2017neural,razavi2019generating,esser2021taming}. Recent codecs substantially advance discrete rate--distortion--perception efficiency: residual quantization~\citep{lee2022autoregressive}, entropy-coding-free grouped tokens in EF-LIC~\citep{cao2026eflic}, and differentiable quantization in RDVQ~\citep{jiang2026rdvq} enrich multi-stream representations, while HyperVQ~\citep{yi2025hypervq} shifts hyperprior entropy modeling into the continuous embedding space for content-adaptive VQ compression. However, deploying these codecs over wireless links exposes a sharp dilemma: entropy-coded bitstreams suffer catastrophic desynchronization under residual bit errors, whereas transmitting raw VQ indices directly leaves decoding vulnerable to abrupt prototype flips. Existing noise-resilient VQ methods---including masked-codebook training~\citep{hu2023robust}, transition-aware CAVQ~\citep{meng2025channel}, and multi-codebook ESC-MVQ~\citep{shin2025esc}---account for noise through codebook regularization or index-assignment plans, yet remain tied to prescribed QAM grids, discrete codeword lookup, or condition-specific plans that complicate cross-SNR deployment. In contrast, AsymVQ-JSCC wraps VQ vocabularies with a modular interface that pairs source-aware irregular constellations with continuous latent reconstruction under one fixed model per rate.

\paragraph{Soft reception and channel denoising.}
Processing channel observations beyond hard symbol decisions dates back to classical soft VQ decoding, such as Hadamard-based posterior estimation~\citep{skoglund1999hadamard}. More recently, SCDM~\citep{mo2025scdm} models corruption of constellation-symbol sequences with an iterative score-based process and denoises received symbols prior to neural image decoding. Nevertheless, posterior codeword averaging restricts estimates to convex combinations of a fixed discrete vocabulary, whereas score-based symbol denoising incurs multi-step sampling latency and still targets constellation-point recovery rather than decoder feature quality. We instead bypass both discrete lookup and iterative denoising with a single affine projection that lifts noisy I/Q observations directly into the spatial decoder's continuous latent space, co-optimized end-to-end with source-aware constellation geometry.

\section{Method}
\label{sec:method}

AsymVQ-JSCC is an asymmetric, ultra-lightweight plug-in interface designed to adapt VQ image codecs to wireless channels without altering their internal encoder or decoder blocks. As illustrated in Figure~\ref{fig:method_architecture}, it wraps the physical channel between the source codebook and the spatial decoder: each token transmits one discrete constellation symbol to comply with digital hardware, whereas the receiver reconstructs from continuous latent features to preserve channel uncertainty under a single fixed model per rate.

\subsection{Plug-In Formulation and Channel Budget}
\label{sec:formulation}

Given an RGB image $\mathbf{x}\in\mathbb{R}^{3\times H\times W}$, the source encoder produces $N=HW/f^2$ spatial tokens $\mathbf{Z}=E(\mathbf{x})\in\mathbb{R}^{N\times d}$ at downsampling factor $f$. Rather than entropy-coding indices into a fragile variable-length bitstream, we couple the source codebook $\mathcal{C}=\{\mathbf{e}_i\}_{i=1}^{K}\subset\mathbb{R}^{d}$ directly to a learned 2D constellation $\mathcal{S}=\{\mathbf{s}_i\}_{i=1}^{K}\subset\mathbb{R}^{2}$ sharing the same index set. Each token $t$ quantizes to its nearest prototype and selects the corresponding I/Q symbol via a plug-in mapper $M$:
\begin{equation}
 i_t=\arg\min_i\|\mathbf{z}_t-\mathbf{e}_i\|_2^2,
 \quad \mathbf{z}^{q}_t=\mathbf{e}_{i_t},
 \quad \mathbf{s}_{i_t}=M(\mathbf{e}_{i_t}).
 \label{eq:source_assignment}
\end{equation}
Because each 2D coordinate occupies exactly one complex I/Q channel use, the channel bandwidth ratio (CBR) is
\begin{equation}
\rho=\frac{N}{3HW}=\frac{1}{3f^2}.
\label{eq:channel_budget}
\end{equation}
Crucially, this formulation decouples vocabulary expressiveness from bandwidth: at a fixed $f$, scaling cardinality $K$ ($256$ in our main rate family) leaves $\rho$ unchanged. At inference, index selection and symbol coordinates depend solely on the input image and frozen weights, requiring no transmitter-side SNR input.

Over an AWGN link at reference symbol power $P$ and SNR $\gamma$ (dB), the received observation $\mathbf{y}_t$ is
\begin{equation}
 \mathbf{y}_t=\mathbf{s}_{i_t}+\mathbf{n}_t,
 \quad \mathbf{n}_t\sim\mathcal{N}(\mathbf{0},\sigma^2\mathbf{I}_2),
 \quad \sigma^2=\frac{P}{2\,10^{\gamma/10}},
 \label{eq:channel}
\end{equation}
while under block Rayleigh fading, receiver CSI equalizes a per-image complex fading gain prior to reception. Instead of snapping $\mathbf{y}_t$ back to a discrete index in $\mathcal{C}$, a lightweight receiver $R$ maps continuous observations directly into the latent space of the spatial decoder $G$ (with token-grid reshaping and $1\times 1$ latent projections included in $E$ and $G$):
\begin{equation}
\hat{\mathbf{z}}_t=R(\mathbf{y}_t),
\qquad \hat{\mathbf{x}}=G(\hat{\mathbf{Z}}).
\label{eq:continuous_path}
\end{equation}
Making this plug-in interface effective requires solving two coupled problems: shaping $\mathcal{S}$ so physical confusion reflects visual similarity, and mapping 2D observations into $d$-dimensional decoder features without discrete lookup loss.

\subsection{Stage I: Source-Aware Physical Geometry}
\label{sec:stage_one}

Assigning codewords arbitrarily to a prescribed regular QAM grid places visually unrelated prototypes in adjacent decision regions, whereas optimizing an unconstrained symbol table ignores the latent geometry already learned in $\mathcal{C}$. Surprisingly, we find that a shared affine projection from $\mathcal{C}$ to the I/Q plane suffices---and even outperforms deeper nonlinear MLP mappers (Appendix~\ref{app:design_sensitivity}). Because VQ codewords exhibit non-uniform usage frequencies, we center and normalize the projected coordinates under empirical codeword probabilities $\pi_i$:
\begin{equation}
\begin{aligned}
 \mathbf{u}_i&=\mathbf{W}_m\mathbf{e}_i+\mathbf{b}_m,
 &\bar{\mathbf{u}}&=\sum_i\pi_i\mathbf{u}_i,\\
 \mathbf{s}_i&=\alpha(\mathbf{u}_i-\bar{\mathbf{u}}),
 &\alpha^2&=\frac{P}{\sum_i\pi_i\|\mathbf{u}_i-\bar{\mathbf{u}}\|_2^2}.
\end{aligned}
\label{eq:constellation_mapping}
\end{equation}
This guarantees zero mean and average transmit power $P$ under the source prior, which is updated via an exponential moving average during joint training and frozen at inference.

However, optimizing $M$ directly from random coordinates with high-level image losses can trap confusable symbols in poor local minima. With the pretrained codec $(E,\mathcal{C},G)$ frozen, we first warm-start the constellation using distance-based soft confusion weights $\omega_{tj}$ (Appendix~\ref{app:soft_assignments}):
\begin{equation}
\begin{aligned}
 \mathcal{L}_{\mathrm{map}}
 &=\mathbb{E}\!\left[\frac1N\sum_{t,j}\omega_{tj}
 \|\operatorname{sg}(\mathbf{z}_t)-\operatorname{sg}(\mathbf{e}_j)\|_2^2\right],\\
 \mathcal{L}_{\mathrm{init}}
 &=\mathcal{L}_{\mathrm{map}}+\lambda_{\mathrm{sep}}\mathcal{L}_{\mathrm{sep}},
\end{aligned}
\label{eq:mapping_loss}
\end{equation}
where $\operatorname{sg}$ stops gradients and $\mathcal{L}_{\mathrm{sep}}$ penalizes distinct symbol pairs closer than a separation margin. Using latent Euclidean distance as a tractable proxy for visual distortion, $\mathcal{L}_{\mathrm{init}}$ organizes semantically similar codewords into neighboring physical regions before end-to-end perceptual refinement.

\begin{figure*}[t]
 \centering
 \includegraphics[width=\linewidth]{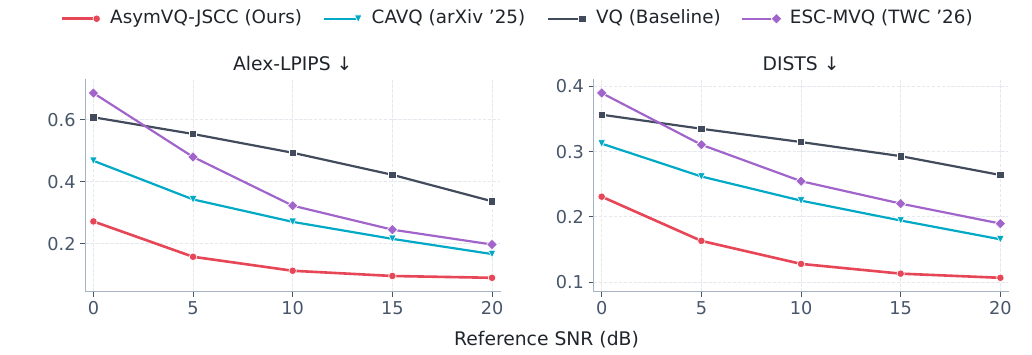}
 \par\vspace{-3pt}
 \caption{\textbf{Superiority over existing VQ transmission paradigms.} Under the same backbone and training loss on Tecnick, AsymVQ-JSCC substantially lowers AlexNet-LPIPS and DISTS across all SNRs compared with discrete-recovery VQ baselines (details in Appendix~\ref{app:matched_vq_rgb256}).}
 \label{fig:matched_vq_snr}
\vspace{-4pt}
\end{figure*}

\begin{figure*}[t]
 \centering
 \includegraphics[width=\linewidth]{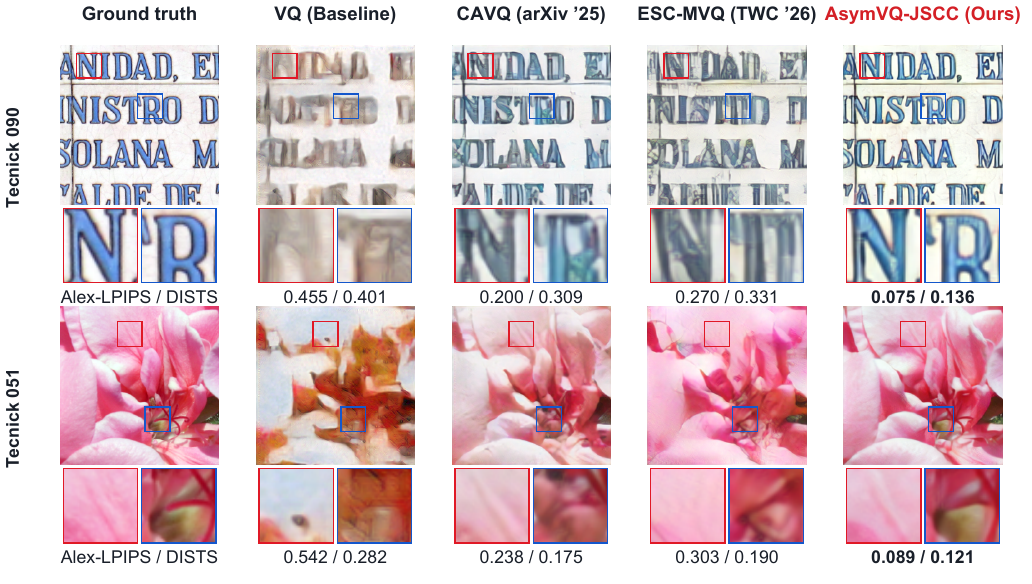}
 \par\vspace{-3pt}
 \caption{\textbf{Visual comparison of VQ paradigms under matched channel noise.} Continuous latent reconstruction avoids the patchy codeword-flip artifacts of discrete lookup, preserving crisp text outlines and delicate petal veins (metrics: AlexNet-LPIPS / DISTS $\downarrow$).}
 \label{fig:controlled_qualitative}
\vspace{-4pt}
\end{figure*}

\begin{figure*}[t]
 \centering
 \includegraphics[width=\linewidth]{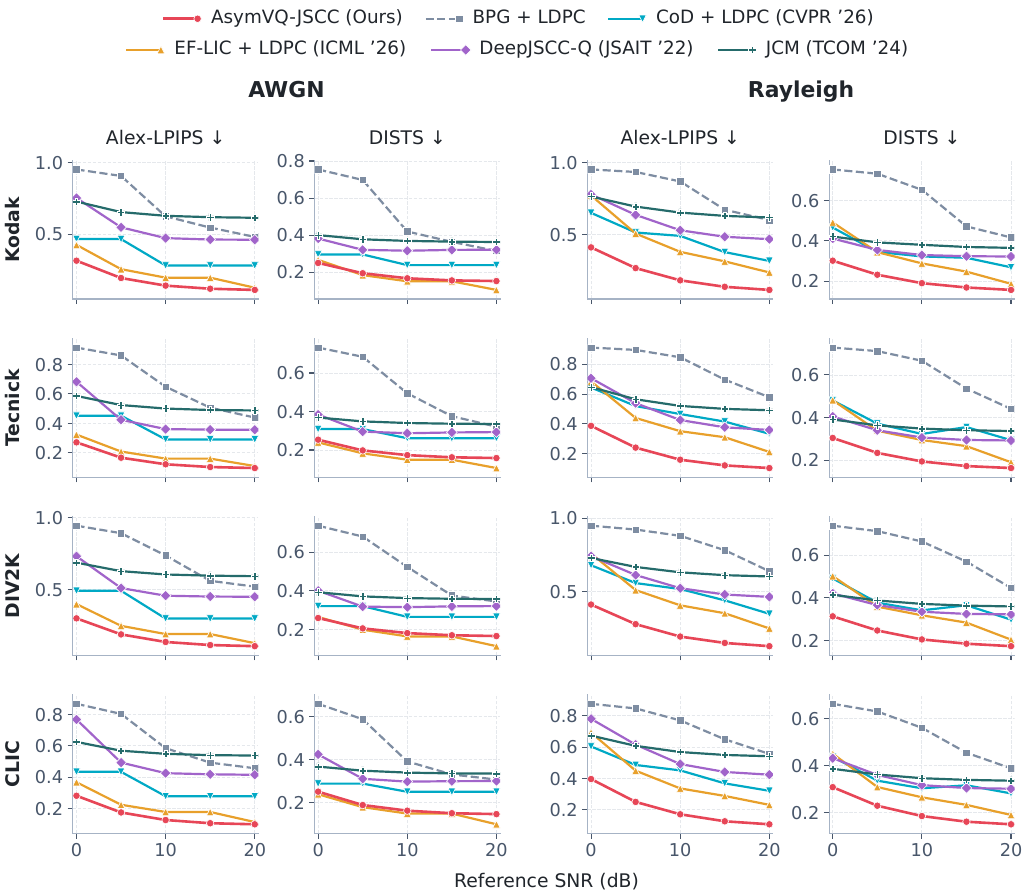}
 \par\vspace{-3pt}
 \caption{\textbf{Single-model robustness across SNRs and fading channels.} Using one fixed model without SNR feedback at CBR $1/192$, AsymVQ-JSCC achieves lower LPIPS than adaptive LDPC links and finite-alphabet JSCC across four benchmarks; DISTS gains over EF-LIC+LDPC hold throughout Rayleigh fading.}
 \label{fig:results_compact}
\vspace{-4pt}
\end{figure*}

\begin{figure*}[t]
 \centering
 \includegraphics[width=\linewidth]{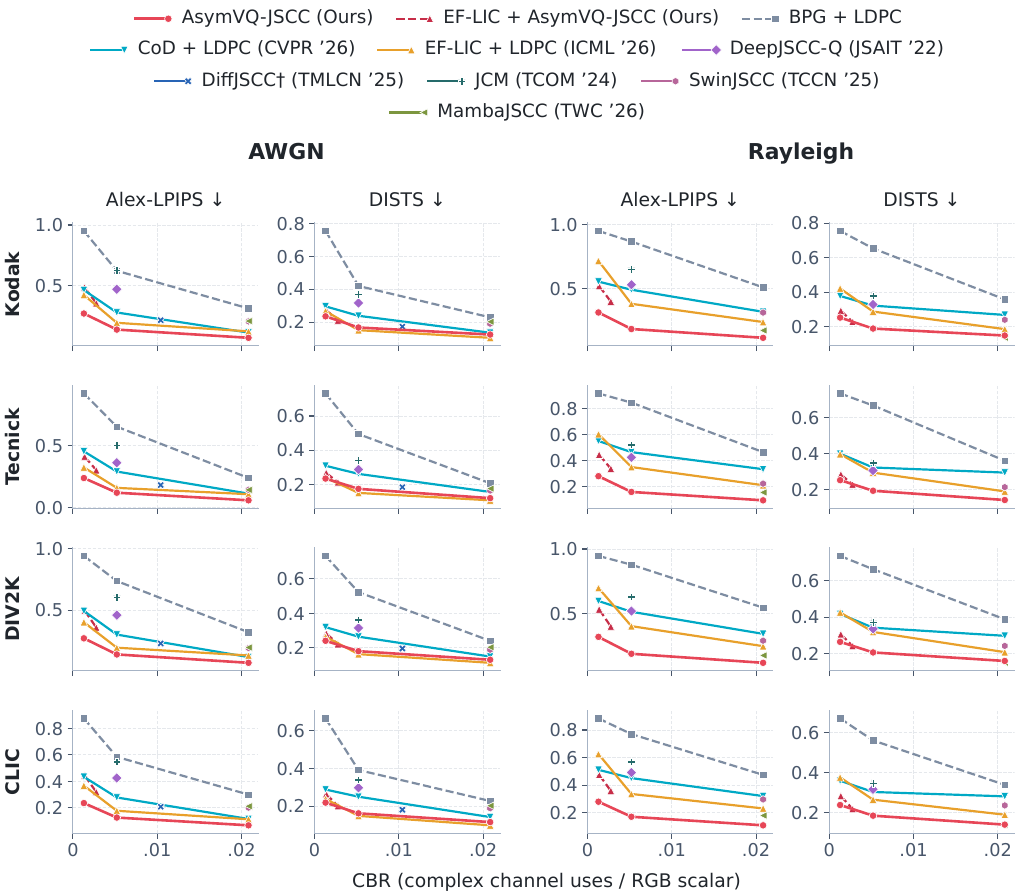}
 \par\vspace{-3pt}
 \caption{\textbf{Rate--perception scaling and plug-in generality.} Across a $16\times$ bandwidth range, AsymVQ-JSCC and its EF-LIC plug-in establish a strong perceptual frontier with large Rayleigh bandwidth savings ($\dagger$: official per-frame power protocol; Appendix~\ref{app:physical_protocol}).}
 \label{fig:system_rd}
 \label{fig:results_rayleigh}
\vspace{-4pt}
\end{figure*}

\subsection{Stage II: Continuous Latent Reconstruction}
\label{sec:stage_two}

At the receiver, hard symbol detection triggers abrupt perceptual artifacts across decision boundaries, whereas score-based channel denoising introduces iterative latency. In our single-scale interface, a single shared affine projection lifts each 2D observation directly into the spatial decoder's $d$-dimensional feature space:
\begin{equation}
R(\mathbf{y}_t)=\mathbf{W}_r\mathbf{y}_t+\mathbf{b}_r,
\qquad \mathbf{W}_r\in\mathbb{R}^{d\times2}.
\label{eq:receiver_map}
\end{equation}
Whenever $\mathbf{W}_r$ has full column rank, distinct I/Q observations remain distinct along a continuous 2D affine manifold in $\mathbb{R}^d$, allowing the nonlinear decoder $G$---through residual convolutions, attention, and SpatialNorm---to fuse fine observation position with spatial context. We warm up $R$ via noiseless image MSE with the codec and Stage~I constellation fixed, prior to noisy joint optimization.

\paragraph{Reconstruction risk under codeword constraints.}
\label{sec:design_analysis}
Why does feeding unrestricted continuous latents to $G$ outperform recovering discrete codewords from $\mathcal{C}$? Consider a single-token affine reconstruction surrogate $g(\mathbf{v})=\mathbf{B}\mathbf{v}+\mathbf{b}$ with fixed vocabulary $\mathcal{C}$ and constellation $\mathcal{S}$. For a token $I\sim\pi$ observed through AWGN with target $g(\mathbf{e}_I)$, Bayes' rule gives the posterior weights
\begin{equation}
 p_i(\mathbf{y})=
 \frac{\pi_i\exp(-\|\mathbf{y}-\mathbf{s}_i\|_2^2/(2\sigma^2))}
 {\sum_j\pi_j\exp(-\|\mathbf{y}-\mathbf{s}_j\|_2^2/(2\sigma^2))}.
 \label{eq:analysis_posterior}
\end{equation}
Writing $\boldsymbol{\mu}=\sum_i p_i\mathbf{e}_i$ and pairwise reconstruction costs $\Delta_{ij}=\Vert{}\mathbf{B}(\mathbf{e}_i-\mathbf{e}_j)\Vert{}_2^2$, let $\mathcal{R}(\mathbf{v}\mid\mathbf{y})=\mathbb{E}[\Vert{}g(\mathbf{v})-g(\mathbf{e}_I)\Vert{}_2^2\mid\mathbf{y}]$ denote the conditional squared-error risk.

\noindent\textbf{Proposition 1.} This risk decomposes as
\begin{equation}
 \mathcal{R}(\mathbf{v}\mid\mathbf{y})
 =\underbrace{\frac12\sum_{i,j}p_i p_j\Delta_{ij}}_{\text{residual ambiguity}}
 +\|\mathbf{B}(\mathbf{v}-\boldsymbol{\mu})\|_2^2.
 \label{eq:risk_decomposition}
\end{equation}
An unrestricted continuous estimate $\mathbf{v}\in\mathbb{R}^d$ attains the irreducible first term at $\boldsymbol{\mu}$, whereas restricting the output to a discrete source codeword $\mathbf{v}\in\mathcal{C}$ incurs an excess penalty
\begin{equation}
 \min_{\mathbf{v}\in\mathcal{C}}\mathcal{R}(\mathbf{v}\mid\mathbf{y})
 -\min_{\mathbf{v}\in\mathbb{R}^{d}}\mathcal{R}(\mathbf{v}\mid\mathbf{y})
 =\min_j\|\mathbf{B}(\mathbf{e}_j-\boldsymbol{\mu})\|_2^2,
 \label{eq:codeword_penalty}
\end{equation}
which is strictly positive whenever $\mathbf{B}\boldsymbol{\mu}\notin\{\mathbf{B}\mathbf{e}_j\}_{j=1}^K$ (proof in Appendix~\ref{app:analysis}). Equations~\eqref{eq:risk_decomposition}--\eqref{eq:codeword_penalty} clarify the complementary roles of our two stages: Stage~I shapes physical geometry to reduce posterior overlaps $p_i p_j$ on high-cost pairs $\Delta_{ij}$, while Stage~II eliminates the discrete-choice penalty in Eq.~\eqref{eq:codeword_penalty} by supplying continuous latents from $R$ directly to nonlinear $G$.

\subsection{Joint Image Reconstruction Training}
\label{sec:joint_training}

Training solely under heavy channel noise over-smooths fine textures at high SNR, whereas training SNR-specific checkpoints sacrifices single-model scalability. After source pretraining, geometry initialization, and receiver warmup, we jointly optimize $E,\mathcal{C},M,R,G$ via straight-through source assignments while transmitting one discrete symbol per token (Appendix~\ref{app:joint_optimization_v9}). Pairing noisy reconstructions $\hat{\mathbf{x}}$ with a shared-parameter noiseless view $\hat{\mathbf{x}}^{(0)}=G(R(\mathbf{S}))$ on transmitted symbols $\mathbf{S}=(\mathbf{s}_{i_t})_{t=1}^{N}$, we~\mbox{minimize}
\begin{equation}
\begin{aligned}
 \mathcal{L}_{\mathrm{joint}}=\mathbb{E}\big[
 &w_n\{\ell_{\mathrm{img}}(\mathbf{x},\hat{\mathbf{x}})+\mathcal{L}_{\mathrm{VQ}}\}\\
 &+w_c\ell_{\mathrm{img}}(\mathbf{x},\hat{\mathbf{x}}^{(0)})\big]
 +\mathcal{L}_{\mathrm{const}},
\end{aligned}
\label{eq:joint_objective}
\end{equation}
where $\ell_{\mathrm{img}}$ combines MSE, LPIPS, and PatchGAN losses, and $\mathcal{L}_{\mathrm{VQ}}$ updates codebook embeddings. The noisy branch adapts feature neighborhoods across sampled SNRs, the clean branch anchors fidelity at exact constellation points, and $\mathcal{L}_{\mathrm{const}}$ regulates nearest-neighbor symbol separation and constellation PAPR. A brief perceptual stage subsequently adds DISTS supervision for the evaluated rate family (Appendix~\ref{app:perceptual_adaptation}).

\paragraph{Plug-in extension to multi-stream VQ codecs.}
\label{sec:token_interface}
Because $M$ and $R$ act strictly at the boundary between codebook entries and decoder latents, extending AsymVQ-JSCC to grouped or residual VQ codecs (e.g., EF-LIC~\citep{cao2026eflic} and RDVQ~\citep{jiang2026rdvq}) simply instantiates stream-wise linear pairs $(M_q, R_q)$ while preserving the codec's native reshaping, residual summation, and context-conditioned assembly (Appendices~\ref{app:grouped_assembly_v9} and~\ref{app:native_ef_esc}).

\section{Experiments}
\label{sec:experiments}

\subsection{Experimental Setup}

We evaluate central $256\times256$ crops across Kodak, Tecnick, DIV2K, and CLIC using AlexNet-LPIPS~\citep{zhang2018unreasonable} and DISTS~\citep{ding2020iqa} as primary perceptual metrics (PSNR in Appendix~\ref{app:system_curves}). We build a simple single-scale VQ backbone with a convolutional encoder--decoder and one 256-entry codebook (Appendix~\ref{app:reference_backbone}). It spans CBRs $\{1/768, 1/192, 1/48\}$, a $16\times$ bandwidth range. At each rate, the entire encoder, codebook, constellation, receiver, and decoder remain fixed across 0--20~dB AWGN and block Rayleigh fading without transmitter-side SNR feedback.

\paragraph{Baselines.}
To isolate the communication interface, we compare against VQ, CAVQ~\citep{meng2025channel}, and ESC-MVQ~\citep{shin2025esc} using the exact same pretrained backbone and training loss. For end-to-end system evaluation, we compare against separated digital links pairing BPG~\citep{bellard2018bpg}, One-step CoD~\citep{jia2026cod}, and EF-LIC~\citep{cao2026eflic} with adaptive 5G LDPC and QAM, alongside learned JSCC transceivers including DeepJSCC-Q~\citep{tung2022deepjscc}, JCM~\citep{bo2024joint}, SwinJSCC~\citep{yang2024swinjscc}, MambaJSCC~\citep{wu2025mambajscc}, and DiffJSCC~\citep{yang2025diffusion}. Full protocols are provided in Appendices~\ref{app:training_details} and~\ref{app:physical_protocol}.

\subsection{VQ Paradigm Comparison}

To test whether asymmetric continuous reconstruction fundamentally outperforms discrete index recovery, we compare VQ transmission paradigms under an identical codec backbone and training loss (Figure~\ref{fig:matched_vq_snr}). Across 0--20~dB AWGN on Tecnick, AsymVQ-JSCC consistently achieves the best perceptual quality, reducing LPIPS by 58.3\% and DISTS by 43.1\% over CAVQ at 10~dB while improving PSNR by 2.79--4.04~dB (Appendix~\ref{app:matched_vq_rgb256}). Visually, lifting noisy observations into continuous latents eliminates the patchy codeword-flip artifacts of hard lookup, preserving crisp text outlines and delicate natural textures (Figure~\ref{fig:controlled_qualitative}).

\subsection{System-Level Comparison}

\paragraph{Single-model robustness.}
Figure~\ref{fig:results_compact} evaluates whether one fixed model can generalize across varying noise and fading conditions without SNR reconfiguration. Across all four benchmarks under both AWGN and Rayleigh fading, AsymVQ-JSCC outperforms BPG+LDPC, CoD+LDPC, DeepJSCC-Q, and JCM at all SNRs, while achieving lower LPIPS than rate-adapted EF-LIC+LDPC throughout 0--20~dB and lower DISTS across all Rayleigh conditions. Unlike separated digital links that suffer cliff effects or fading outages, continuous reception degrades gracefully by utilizing surviving structural cues from every channel realization.

\paragraph{Rate--perception scaling.}
Figure~\ref{fig:system_rd} tests scalability across bitrates over a $16\times$ bandwidth range. Under Rayleigh fading, AsymVQ-JSCC establishes a strong perceptual frontier across budgets, cutting channel uses by over 87\% in LPIPS BD-rate relative to EF-LIC+LDPC across all four benchmarks (Appendix~\ref{app:matched_receiver_timing}).

\subsection{Plug-In Generality and Mechanism Analysis}

\paragraph{Plug-in transfer to modern codecs.}
To verify that AsymVQ-JSCC acts as a general plug-in rather than a backbone-specific design, we attach it directly to grouped and residual VQ codecs (EF-LIC and RDVQ) while leaving their internal token assembly untouched. On EF-LIC, our interface supports native $256\times256$ inputs at 272 uses---infeasible for LDPC without spatial downsampling (Figure~\ref{fig:system_rd})---and saves 33\%--50\% Rayleigh BD-rate over EF-LIC+LDPC (Appendices~\ref{app:ef_native_paired} and~\ref{app:matched_receiver_timing}). Even with frozen source encoders and codebooks, it improves PSNR by up to 5.6~dB on EF-LIC and 6.2~dB on RDVQ over regular-QAM lookup (Appendix~\ref{app:adaptation_controls}).

\paragraph{Validating geometry and continuous reception.}
Controlled ablations isolate both stages of our interface. At the transmitter, our simple linear mapper outperforms deeper nonlinear MLPs in perceptual quality across rates (Appendix~\ref{app:design_sensitivity}). At the receiver, we hold the trained model and channel observations fixed: codebook projection lowers PSNR and raises LPIPS across the tested SNRs, while whole-packet constellation snapping also worsens all three dataset means (Appendices~\ref{app:receiver_intervention} and~\ref{app:s3_same_observation}), validating the benefit of continuous estimates predicted by Proposition~1.

\paragraph{Comparison with soft receivers and runtime.}
Finally, we test whether soft estimation or channel denoising can match direct latent projection. At 10~dB, our learned interface improves all three metrics over posterior codeword averaging. In a separate paired control, direct raw-IQ decoding outperforms SCDM denoising~\citep{mo2025scdm} across the measured SNRs (Appendices~\ref{app:adaptation_controls} and~\ref{app:scdm_paired}). The matched RDVQ interface takes 0.21~ms versus 0.40~ms for hard lookup. Our simple VQ backbone takes 20--24~ms per $256\times256$ image on an RTX4090 at batch size one; EF-LIC with our interface takes 16--20~ms. Both are over two orders of magnitude faster than the evaluated diffusion-based JSCC implementations (Appendix~\ref{app:matched_receiver_timing}).

\section{Conclusion}
\label{sec:conclusion}

We introduced AsymVQ-JSCC, an ultra-lightweight plug-in interface for \emph{discrete transmission, continuous reconstruction}. Grounded in an affine risk decomposition, its source-aware mapper aligns constellation geometry with semantic similarity, while its continuous receiver preserves noisy observations for spatial reconstruction. One fixed model per rate operates across SNRs and fading channels without transmitter reconfiguration. Experiments demonstrate perceptual gains over prior VQ transmission paradigms, bandwidth savings under Rayleigh fading, and transfer from our simple single-scale backbone to EF-LIC and RDVQ.

\paragraph{Appendix roadmap.}
Appendix~\ref{app:analysis} provides the proof and a worked example; \ref{app:training_details} details our VQ backbone (Figure~\ref{fig:reference_backbone}), training, and token assembly; \ref{app:physical_protocol} specifies channel, power, and LDPC protocols. Appendices~\ref{app:system_curves}--\ref{app:evaluation_protocols} report full-metric benchmarks, visual comparisons, and design ablations; \ref{app:adaptation_controls} covers frozen-source transfer, matched VQ baselines, BD-rate, and runtime; \ref{app:native_ef_esc} evaluates native EF-LIC against ESC-MVQ; and \ref{app:receiver_controls} examines fixed-observation reception and SCDM denoising.

\section*{LLM Usage Statement}
ChatGPT assisted with writing and editing author-produced text (\textbf{Assist}). For code and implementation, authors reviewed, edited, or approved tool-generated work (\textbf{Generate}).

\clearpage
\onecolumn
\let\cvprsection\fullsection
\let\cvprsubsection\fullsubsection
\let\paragraph\fullparagraph
\captionsetup{hypcap=false}
\makeatletter
\setlength{\@fptop}{0pt}
\makeatother
\pdfbookmark[0]{Supplementary Material}{supplement}
\begin{center}
{\Large\bfseries Supplementary Material\par}
\medskip
{\large\bfseries Constellation Shaping for Continuous Reconstruction:\\
A Paradigm for Vector-Quantized JSCC\par}
\end{center}
\medskip
\section*{Overview of the Supplementary Material}
This supplement connects the analysis of continuous reconstruction to its implementation, system comparisons, and controlled experiments. The sections follow the roadmap in the main paper.

\paragraph{Appendix~\ref{app:analysis}: why geometry and reconstruction matter.}
The proof decomposes conditional reconstruction risk into channel-induced ambiguity and the cost of restricting an estimate to a source codeword. A two-codeword example shows how a continuous estimate halves the conditional squared error at an equally ambiguous observation.

\paragraph{Appendix~\ref{app:training_details}: architecture and optimization.}
Figure~\ref{fig:reference_backbone} and Tables~\ref{tab:backbone_dimensions}--\ref{tab:notation} specify the VQ backbone and 22-scalar wireless interface. The section gives soft-assignment gradients, initialization and joint-training stages, perceptual refinement, and stream-wise assembly for grouped and residual codecs.

\paragraph{Appendix~\ref{app:physical_protocol}: channel and comparison protocols.}
This section defines reference SNR, fixed training-set power calibration, repeated AWGN and block-Rayleigh observations, and LDPC framing and decoding. It also specifies development-set source/profile selection and the native operating configurations used by each baseline.

\paragraph{Appendix~\ref{app:system_curves}: system quality and visual reconstruction.}
Figures~\ref{fig:system_qual_awgn}--\ref{fig:system_qual_rayleigh} compare reconstructed texture and structure. Figures~\ref{fig:system_snr_metrics_awgn}--\ref{fig:system_rd_metrics_rayleigh} report LPIPS, DISTS, and PSNR across SNR and channel budget on four datasets. Appendix~\ref{app:ef_native_paired} examines native RGB256 transmission at 272 uses, including source-file accounting and frame feasibility.

\paragraph{Appendix~\ref{app:evaluation_protocols}: interface design and mechanisms.}
Figure~\ref{fig:constellation_study} visualizes source-aware physical geometry. Table~\ref{tab:component_study} and Figure~\ref{fig:component_convergence} isolate geometry, initialization, and clean-view supervision under a unified perceptual optimization schedule. Appendix~\ref{app:design_sensitivity} examines cardinality, mapper architecture, and PAPR targets. Appendices~\ref{app:qualitative}--\ref{app:receiver_intervention} show frozen-checkpoint cross-SNR reconstruction and quantify inference-time source-codebook projection.

\paragraph{Appendix~\ref{app:adaptation_controls}: transfer, matched baselines, and efficiency.}
Frozen-source transfer yields gains up to 5.64~dB for EF-LIC and 6.23~dB for RDVQ (Figure~\ref{fig:crossdomain_fullset_psnr}). Appendix~\ref{app:matched_vq_rgb256} compares four matched VQ routes, including high-frequency reconstructions (Figure~\ref{fig:qualitative_tecnick100}). Appendix~\ref{app:system_runtime} presents budget-specific latency--quality plots, Rayleigh LPIPS BD-rate savings of 87.43--88.69\%, and a measured 0.061--0.112~ms interface cost (Tables~\ref{tab:bd_rate_expanded}--\ref{tab:interface_timing}).

\paragraph{Appendix~\ref{app:native_ef_esc}: joint native-codec adaptation.}
Figure~\ref{fig:native_ef_esc} evaluates jointly adapted EF-LIC against ESC-MVQ on full-resolution Kodak images at 3,504 complex uses across 0--20~dB AWGN.

\paragraph{Appendix~\ref{app:receiver_controls}: paired reception controls.}
Fixed-observation interventions compare continuous reception, constellation snapping, and codebook projection using aligned local error maps (Figure~\ref{fig:s3_noiseless_full}). The SCDM study separately compares direct raw-IQ decoding with iterative channel denoising in reconstruction quality and receiver time (Table~\ref{tab:scdm_paired}).

\clearpage
\appendix
\setcounter{figure}{0}
\setcounter{table}{0}
\setcounter{equation}{0}
\renewcommand{\thefigure}{S\arabic{figure}}
\renewcommand{\thetable}{S\arabic{table}}
\renewcommand{\theequation}{S\arabic{equation}}
\renewcommand{\theHfigure}{supp.\arabic{figure}}
\renewcommand{\theHtable}{supp.\arabic{table}}
\renewcommand{\theHequation}{supp.\arabic{equation}}
\section{Analysis of Geometry and Continuous Recovery}
\label{app:analysis}

\subsection{Proof of Proposition 1}

Consider the single-token surrogate of Section~\ref{sec:design_analysis}, with fixed source codebook, constellation, and affine reconstruction map $g(\mathbf{v})=\mathbf{B}\mathbf{v}+\mathbf{b}$. Assume $\sigma^2>0$ and $\pi_i\geq0$ with $\sum_i\pi_i=1$. The conditional probabilities in Eq.~(\ref{eq:analysis_posterior}) follow directly from Bayes' rule and the isotropic Gaussian likelihood.

For a fixed observation $\mathbf{y}$, abbreviate $p_i=p_i(\mathbf{y})$ and $\boldsymbol{\mu}=\sum_i p_i\mathbf{e}_i$. Expanding the conditional risk around $\boldsymbol{\mu}$ gives
\begin{equation}
\begin{aligned}
    \mathcal{R}(\mathbf{v}\mid\mathbf{y})
    &=\sum_i p_i\|\mathbf{B}(\mathbf{v}-\mathbf{e}_i)\|_2^2\\
    &=\|\mathbf{B}(\mathbf{v}-\boldsymbol{\mu})\|_2^2
      +\sum_i p_i\|\mathbf{B}(\mathbf{e}_i-\boldsymbol{\mu})\|_2^2,
\end{aligned}
\end{equation}
because the cross term contains $\sum_i p_i(\boldsymbol{\mu}-\mathbf{e}_i)=\mathbf{0}$. The remaining variance term satisfies
\begin{equation}
\begin{aligned}
    \sum_i p_i\|\mathbf{B}(\mathbf{e}_i-\boldsymbol{\mu})\|_2^2
    &=\sum_i p_i\|\mathbf{B}\mathbf{e}_i\|_2^2
      -\|\mathbf{B}\boldsymbol{\mu}\|_2^2\\
    &=\frac12\sum_{i,j}p_i p_j
      \|\mathbf{B}(\mathbf{e}_i-\mathbf{e}_j)\|_2^2.
\end{aligned}
\end{equation}
This proves Eq.~(\ref{eq:risk_decomposition}). The unconstrained minimum is attained at $\mathbf{v}=\boldsymbol{\mu}$, or at any $\mathbf{v}$ with $\mathbf{B}\mathbf{v}=\mathbf{B}\boldsymbol{\mu}$. Restricting $\mathbf{v}$ to the finite set $\mathcal{C}$ yields Eq.~(\ref{eq:codeword_penalty}). The penalty is positive exactly when $\mathbf{B}\boldsymbol{\mu}\notin\{\mathbf{B}\mathbf{e}_j\}_{j=1}^{K}$. A nearest-symbol receiver need not attain even this best codeword-constrained risk, since minimum symbol error and minimum reconstruction error need not select the same codeword.

\subsection{A Two-Codeword Example}

Suppose $K=2$, $p_1(\mathbf{y})=p_2(\mathbf{y})=1/2$, and $\Delta_{12}>0$. Selecting either codeword gives conditional reconstruction risk $\Delta_{12}/2$. The intermediate estimate $\boldsymbol{\mu}=(\mathbf{e}_1+\mathbf{e}_2)/2$ gives risk $\Delta_{12}/4$. The intermediate estimate halves the conditional squared error at this equally ambiguous observation, illustrating how retaining uncertainty changes the reconstruction decision.

More generally, $p_1(\mathbf{y})p_2(\mathbf{y})\Delta_{12}$ separates the frequency and strength of ambiguity from its reconstruction cost. Physical distances and source priors determine the conditional weights, while the source representations and reconstruction map determine $\Delta_{12}$. The relevant constellation objective is therefore sensitive to source relationships, rather than only to symbol separability.

\subsection{Scope of the Analysis}

Proposition 1 isolates the reconstruction decision for a discrete source token under affine squared-error reconstruction. Its two terms distinguish ambiguity induced by the physical channel from the cost of selecting one source codeword. The image system jointly learns its source representation, physical geometry, and spatial decoder using the reconstruction objective in Eq.~(\ref{eq:image_loss}).

The implemented single-scale receiver $R(\mathbf{y})=\mathbf{W}_r\mathbf{y}+\mathbf{b}_r$ produces an affine feature subspace of dimension at most two. Its coordinates vary continuously with I/Q observations and feed the nonlinear spatial decoder. Joint training learns this subspace, the constellation, and the decoder together. The decomposition applies to regular and learned constellations: changing geometry changes the ambiguity weights, while changing the reconstruction rule changes the discrete-choice term.

\section{Training Details and Notation}
\label{app:training_details}

\paragraph{Reference single-scale VQ backbone.}
\label{app:reference_backbone}
Our reference implementation uses a simple convolutional encoder--decoder with residual blocks and attention, a single latent grid, and one $K=256$ codebook with embedding dimension $d=4$. The spatial decoder uses SpatialNorm. For $256\times256$ inputs, downsampling factors $f\in\{16,8,4\}$ produce $16\times16$, $32\times32$, and $64\times64$ token grids and respectively 256, 1,024, and 4,096 complex channel uses. Each rate has its own fixed model; its encoder, codebook, constellation, receiver, and decoder are shared across tested SNRs and channels. The direct-symbol path uses no hyperprior or entropy coder. Table~\ref{tab:runtime_current256} reports 20.11--24.31~ms for the complete RGB256 path on an RTX4090 at batch size one.

\begin{figure}[htbp]
\centering
\includegraphics[width=\linewidth]{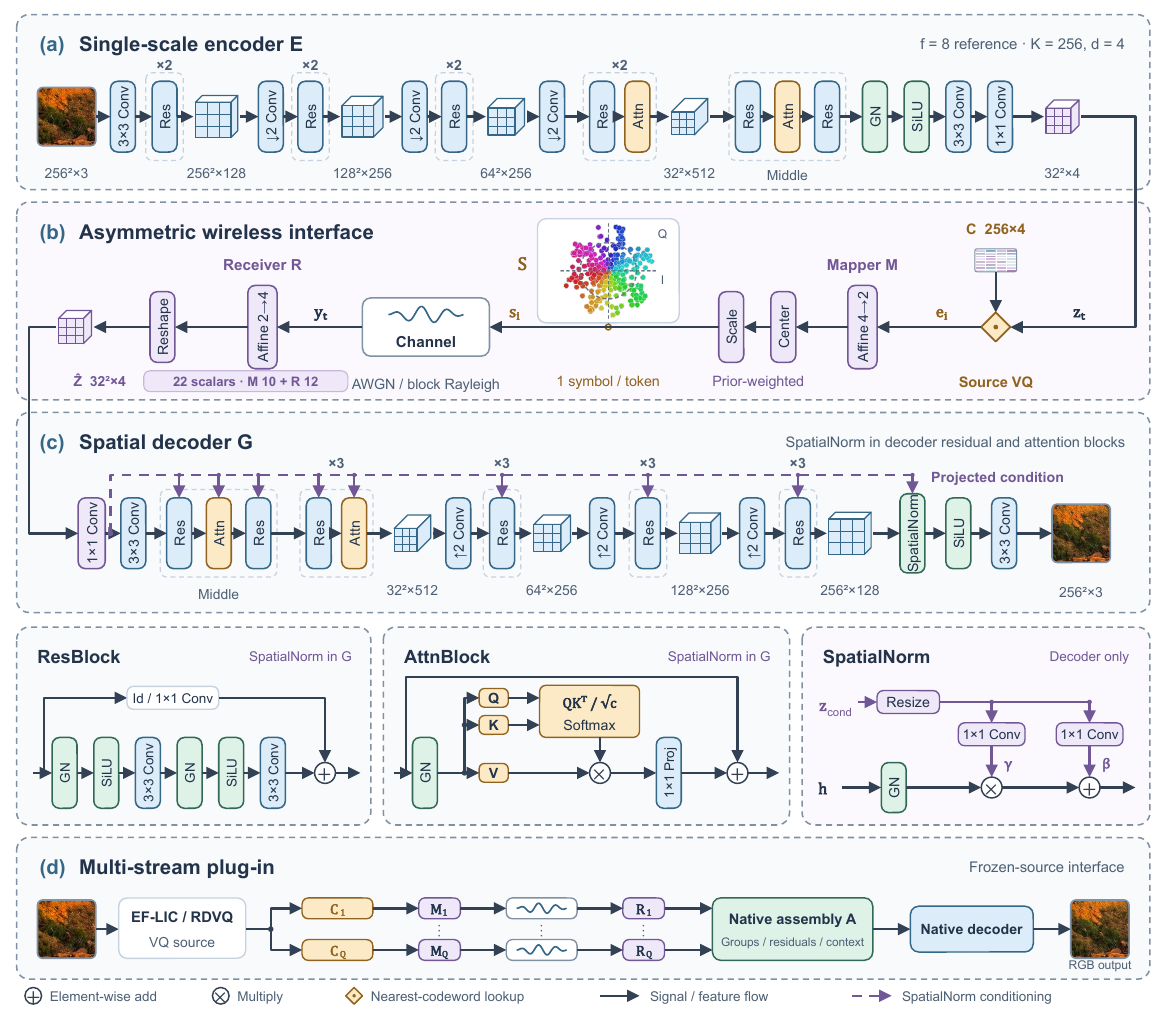}
\caption{\textbf{The $f=8$ reference backbone and asymmetric wireless interface.} (a) The single-scale encoder produces a $32\times32$ grid of four-dimensional tokens. (b) Nearest-codeword lookup selects the transmitted symbol. The inset shows all 256 learned I/Q coordinates from the frozen reference checkpoint. An affine receiver lifts the observations to continuous latents. (c) The decoder uses the projected latent to condition SpatialNorm. (d) The same interface applies stream by stream to frozen VQ codecs such as EF-LIC and RDVQ.}
\label{fig:reference_backbone}
\end{figure}

\begin{table}[htbp]\centering\small
\caption{\textbf{Reference network dimensions and parameters.} The $f=8$ instance is instantiated from the same configuration and frozen checkpoint as the main system evaluation. Encoder stages contain two residual blocks; decoder stages contain three. Attention operates at spatial size $32\times32$ and in the middle block.}
\label{tab:backbone_dimensions}
\begin{tabular}{lll}\toprule
Module & Spatial dimensions / channels ($f=8$) & Parameters\\\midrule
Encoder & $256^2\!\times128\to128^2\!\times256\to64^2\!\times256\to32^2\!\times512\to32^2\!\times4$ & 27,397,764\\
Encoder latent projection & $32^2\!\times4\to32^2\!\times4$ & 20\\
Source codebook & $256\times4$ & 1,024\\
\textbf{Mapper / receiver} & $4\to2$ / $2\to4$ & \textbf{22}\\
Decoder latent projection & $32^2\!\times4\to32^2\!\times4$ & 20\\
Decoder & $32^2\!\times512\to64^2\!\times256\to128^2\!\times256\to256^2\!\times128\to256^2\!\times3$ & 40,369,155\\
\bottomrule\end{tabular}\end{table}

\subsection{Notation and Module Boundaries}

Lowercase bold symbols denote individual vectors or images, and uppercase bold symbols denote collections of tokens or learned matrices. The source vocabulary and physical constellation are distinguished as $\mathcal{C}$ and $\mathcal{S}$. The same index $i$ identifies the source codeword $\mathbf{e}_i$ and its associated physical point $\mathbf{s}_i$; a token position is indexed by $t$. We use $K$ for their common cardinality because every source codeword is associated with one constellation point. The codeword dimension is $d$, and $N$ is the number of transmitted symbols.

\begin{table}[htbp]
\centering
\caption{Notation for source representation, transmission, and reconstruction.}
\label{tab:notation}
\begin{tabular}{ll}
\hline
Symbol & Meaning \\
\hline
$\mathbf{x},\hat{\mathbf{x}}$ & Input image and noisy-channel reconstruction \\
$E,G$ & Source encoder and image decoder, including latent projections \\
$M,R$ & Normalized physical mapper and continuous receiver \\
$\mathbf{z}_t,\mathbf{z}^{q}_t$ & Encoder token and selected source-codeword vector \\
$\mathcal{C},\mathbf{e}_i$ & Source codebook and its $i$th entry in $\mathbb{R}^{d}$ \\
$\mathcal{S},\mathbf{s}_i$ & Physical constellation and its $i$th point in $\mathbb{R}^{2}$ \\
$i_t$ & Source index selected at token position $t$ \\
$\mathbf{y}_t,\hat{\mathbf{z}}_t$ & Channel observation and receiver latent \\
$\pi_i,p_i(\mathbf{y})$ & Codeword usage prior and analysis-only conditional probability \\
$\hat{\mathbf{x}}^{(0)}$ & Noiseless auxiliary reconstruction \\
$f,N,d,K$ & Downsampling factor, token count, latent dimension, vocabulary size \\
$P,\gamma,\sigma^2$ & Average symbol power, SNR in dB, noise variance per real axis \\
\hline
\end{tabular}
\end{table}

The encoder-side $1\times1$ latent projection is included in $E$, and the decoder-side $1\times1$ projection is included in $G$. Both projections are part of the source codec and are shared between noiseless and noisy reconstruction views. This notation suppresses internal network blocks while preserving the distinction between source-VQ latents, physical observations, and receiver latents.

\subsection{Soft Assignments for Initialization and Joint Gradients}
\label{app:soft_assignments}

For AWGN-based mapper initialization, $\mathbf{y}_t=\mathbf{s}_{i_t}+\mathbf{n}_t$ and the weights in Eq.~(\ref{eq:mapping_loss}) are
\begin{equation}
    \omega_{tj}=
    \frac{\exp(-\|\mathbf{y}_t-\mathbf{s}_j\|_2^2/\tau_m)}
         {\sum_k\exp(-\|\mathbf{y}_t-\mathbf{s}_k\|_2^2/\tau_m)}.
    \label{eq:proxy_weights}
\end{equation}
The source assignment used for the straight-through gradients in Eq.~(\ref{eq:straight_through}) is
\begin{equation}
    a_{ti}=\frac{\exp(-\|\mathbf{z}_t-\mathbf{e}_i\|_2^2/\tau_s)}
                 {\sum_j\exp(-\|\mathbf{z}_t-\mathbf{e}_j\|_2^2/\tau_s)}.
    \label{eq:source_soft_weights}
\end{equation}
The positive temperatures $\tau_m$ and $\tau_s$ control assignment sharpness in physical and source space, respectively: smaller values concentrate weights on closer candidates. Transmission power is set independently by the normalization in Eq.~(\ref{eq:constellation_mapping}). The physical weights $\omega_{tj}$ are distance-based initialization weights with a uniform prior; $p_i(\mathbf{y})$ additionally incorporates the source prior in the analysis. Initialization uses $\omega_{tj}$ to weight source-space distortion, and Stage II uses the image objective. A hard proxy decision supplies the Stage I error-rate diagnostic.
\Needspace{6\baselineskip}
\subsection{Optimization Schedule}

The two method stages organize four successive optimization steps:
\begin{enumerate}
    \item \textbf{Source-codec pretraining.} Optimize $E,G,\mathcal{C}$ with image reconstruction, source-VQ, perceptual, and adversarial losses.
    \item \textbf{Constellation initialization.} Freeze $E,G,\mathcal{C}$ and optimize $M$ with the soft-confusion surrogate and separation regularization. Save the resulting numerical constellation.
    \item \textbf{Receiver warmup.} Freeze the source codec and numerical constellation, and optimize only $R$ using noiseless image MSE. VQ, LPIPS, and adversarial objectives are inactive in this step.
    \item \textbf{Joint JSCC training.} Optimize $E,G,\mathcal{C},M,R$ using Eq.~(\ref{eq:joint_objective}). Recompute the constellation as the source codebook and mapper change.
\end{enumerate}

The AWGN reference configuration uses $K=256$, $d=4$, and $P=1$. Supported downsampling factors are $f\in\{4,8,16\}$. We use $w_n=w_c=1$, $\lambda_p=1$, $\lambda_g=0.1$, $\beta=0.25$, $m_{\mathrm{nn}}=0.05$, $\kappa=2.5$, $\lambda_{\mathrm{nn}}=1$, and $\lambda_{\mathrm{papr}}=0.05$. Constellation initialization uses $\lambda_{\mathrm{sep}}=0.01$ and no additional peak-power penalty. In joint training, the all-pairs separation and additional peak-power penalties have zero weight; only the nearest-neighbor and uniform-PAPR terms are active. The coefficient $\beta$ multiplies the second term in Eq.~(\ref{eq:vq_loss}), following the source-VQ convention in the method specification. Pixel and latent squared-error losses are expressed as means over their elements, while the source-space distances in Eq.~(\ref{eq:mapping_loss}) are squared Euclidean distances summed over the $d$ features.

During joint training, source assignments update the empirical prior $\pi_i$ through an exponential moving average. The prior is not updated during validation or inference. For this reference configuration, training SNR is sampled uniformly on $[0,25]$ dB, and validation uses the grid $\{0,5,10,15,20,25\}$ dB. Checkpoint selection uses the mean noisy-channel PSNR on this grid.

\subsection{Adversarial Supervision and Power Conventions}

For the original $f=8$ reference model, Adam uses learning rates $5\times10^{-5}$ for the shared generator group, $10^{-5}$ for the physical mapper, and $5\times10^{-5}$ for the discriminator, with $(\beta_1,\beta_2)=(0.5,0.9)$ and no learning-rate scheduler. The receiver is optimized with the shared generator group. Training uses two GPUs with two images per device.

Let $D$ denote the PatchGAN discriminator, with its output averaged over patch scores when used in the generator objective. For either reconstructed view $\tilde{\mathbf{x}}$, the generator term is $\ell_{\mathrm{adv}}(\tilde{\mathbf{x}})=-D(\tilde{\mathbf{x}})$. The discriminator is optimized separately with the real-image hinge term $[1-D(\mathbf{x})]_+$ and fake-image hinge term $[1+D(\operatorname{sg}(\tilde{\mathbf{x}}))]_+$, summing the discriminator objectives for noiseless and noisy reconstructions. In the reference joint-training configuration, adversarial terms are inactive during the first 1,000 steps. The discriminator is absent at inference.

The AWGN variance uses the source-usage-weighted power $P=\sum_i\pi_i\|\mathbf{s}_i\|_2^2$. The uniform-weighted PAPR diagnostic instead uses
\begin{equation}
    \operatorname{PAPR}_{u}(\mathcal{S})
    =\frac{\max_i\|\mathbf{s}_i\|_2^2}
           {K^{-1}\sum_i\|\mathbf{s}_i\|_2^2}.
\end{equation}
Thus channel power averages symbols according to source usage, whereas the PAPR regularizer averages the finite constellation uniformly. For a real two-dimensional symbol, $\mathbb{E}\|\mathbf{n}_t\|_2^2=2\sigma^2$, explaining the factor of two in Eq.~(\ref{eq:channel}). The nominal index length is $\log_2 K$ bits per token when $K$ is a power of two, giving $\log_2 K/f^2$ raw bits per spatial pixel. The physical budget remains one complex use per token, independently of this nominal index length.

The main physical-channel comparison additionally fits a fixed amplitude scale on independent training images and removes that scale at the receiver. This aligns all methods to a shared training-power reference while preserving each model's constellation and reconstruction mapping. Appendix~\ref{app:physical_protocol} defines the resulting physical noise level and measured test energy.

\paragraph{Numerical details.}
The implementation clamps the proxy temperature below at $10^{-6}$ and stabilizes the uniform-PAPR denominator with a positive numerical floor. The all-pairs separation penalty differs from the nearest-neighbor term in Eq.~(\ref{eq:constellation_regularizers}); only the latter is active in joint training.

\subsection{Image Losses and Joint Optimization}
\label{app:joint_optimization_v9}

The source codec is pretrained with image reconstruction and a VQ penalty. We use
\begin{equation}
 \ell_{\mathrm{img}}(\mathbf{x},\tilde{\mathbf{x}})
 =d_{\mathrm{MSE}}+\lambda_p d_{\mathrm{LPIPS}}+\lambda_g\ell_{\mathrm{adv}},
 \label{eq:image_loss}
\end{equation}
where the image arguments are shared across terms and $\ell_{\mathrm{adv}}$ is the generator's PatchGAN loss. The source-VQ term is
\begin{equation}
 \mathcal{L}_{\mathrm{VQ}}
 =\frac{\|\operatorname{sg}(\mathbf{Z}^{q})-\mathbf{Z}\|_F^2
 +\beta\|\mathbf{Z}^{q}-\operatorname{sg}(\mathbf{Z})\|_F^2}{Nd}.
 \label{eq:vq_loss}
\end{equation}
After mapper initialization and receiver warmup, we jointly update $E,\mathcal{C},M,R,G$. A straight-through source assignment propagates image gradients while transmitting one selected symbol:
\begin{equation}
 \mathbf{a}^{\mathrm{ST}}_t
 =\operatorname{onehot}(i_t)+\mathbf{a}_t-\operatorname{sg}(\mathbf{a}_t),
 \quad \mathbf{s}_{i_t}=\sum_i a^{\mathrm{ST}}_{ti}\mathbf{s}_i.
 \label{eq:straight_through}
\end{equation}
The soft source weights $\mathbf{a}_t$ and corresponding VQ gradients are given in Appendix~\ref{app:soft_assignments}.

Noisy and noiseless reconstructions share symbols and parameters. Let $\mathbf{S}=(\mathbf{s}_{i_t})_{t=1}^{N}$ be the transmitted symbol sequence. With $\hat{\mathbf{x}}^{(0)}=G(R(\mathbf{S}))$, the joint objective is
\begin{equation}
\begin{aligned}
 \mathcal{L}_{\mathrm{joint}}=\mathbb{E}\big[
 &w_n\{\ell_{\mathrm{img}}(\mathbf{x},\hat{\mathbf{x}})+\mathcal{L}_{\mathrm{VQ}}\}\\
 &+w_c\ell_{\mathrm{img}}(\mathbf{x},\hat{\mathbf{x}}^{(0)})\big]
 +\mathcal{L}_{\mathrm{const}}.
\end{aligned}
\label{eq:joint_objective_supp}
\end{equation}
The noisy branch trains reconstruction across channel-induced neighborhoods, and the noiseless branch trains fidelity at constellation points. The VQ term enters once. Constellation regularization combines nearest-neighbor separation and uniform-constellation PAPR:
\begin{equation}
\begin{aligned}
 \mathcal{L}_{\mathrm{const}}&=\lambda_{\mathrm{nn}}\mathcal{L}_{\mathrm{nn}}
 +\lambda_{\mathrm{papr}}\mathcal{L}_{\mathrm{papr}},\\
 \mathcal{L}_{\mathrm{nn}}&=\frac1K\sum_i
 [m_{\mathrm{nn}}-\min_{j\ne i}\|\mathbf{s}_i-\mathbf{s}_j\|_2]_+^2,\\
 \mathcal{L}_{\mathrm{papr}}&=
 \left[\frac{\max_i\|\mathbf{s}_i\|_2^2}{K^{-1}\sum_i\|\mathbf{s}_i\|_2^2}-\kappa\right]_+.
\end{aligned}
\label{eq:constellation_regularizers}
\end{equation}
Here $[a]_+=\max(0,a)$. The reference model uses $d=4$, $K=256$, $P=1$, and joint training SNR sampled over 0--25~dB. Appendix~\ref{app:training_details} gives the optimization schedule, loss weights, and power conventions.

\paragraph{Perceptual training stage.}
\label{app:perceptual_adaptation}
After joint reconstruction training, each $K=256$ model at $f\in\{16,8,4\}$ is optimized with an additional $0.1d_{\mathrm{DISTS}}$ on both clean and noisy reconstruction views, retaining the MSE, AlexNet-LPIPS, adversarial, source-VQ, and constellation terms. This stage uses 2,000 generator updates with an effective batch of four, continuing the optimizer state and learning rates from the joint-training checkpoint.

Candidates at 500, 1,000, 1,500, and 2,000 updates are selected by mean DISTS over $\{0,5,10,15,20,25,30\}$~dB on an independent 128-image development split; ties favor the earlier checkpoint. The selected models use 1,000 updates at $f=16$ and 2,000 at $f=8,4$, and remain fixed across test channels, SNRs, and metrics. Their training-set amplitude calibration and RGB8 evaluation follow Appendix~\ref{app:physical_protocol}.

\paragraph{Other VQ source structures.}
\label{app:grouped_assembly_v9}
A source codec produces token streams $\{\mathbf{i}^{(q)}\}_{q=1}^{Q}$ with codebooks $\mathcal{C}^{(q)}$, corresponding to scales, spatial groups, or residual levels. Each stream selects physical symbols, passes through the channel, and supplies continuous features to the source decoder:
\begin{equation}
\begin{aligned}
 \mathbf{S}^{(q)}&=M_q(\mathcal{C}^{(q)}[\mathbf{i}^{(q)}]),\quad
 \mathbf{Y}^{(q)}=\mathcal{H}(\mathbf{S}^{(q)}),\\
 \hat{\mathbf{Z}}^{(q)}&=R_q(\mathbf{Y}^{(q)}),\\
 \hat{\mathbf{x}}&=G\bigl(A(\{\hat{\mathbf{Z}}^{(q)}\}_{q=1}^{Q})\bigr).
\end{aligned}
\label{eq:token_stream_interface}
\end{equation}
The assembly operation $A$ preserves feature reshaping, residual sums, and context-conditioned reconstruction using receiver-side context. With one symbol per token, the budget is $(\sum_q N_q+N_{\mathrm{aux}})/(3HW)$, including auxiliary transmissions. The frozen-source EF-LIC/RDVQ controls use affine receivers; the joint native EF-LIC extension adds a residual MLP (Appendix~\ref{app:native_ef_esc}).

\section{Physical-Channel Comparison Protocol}
\label{app:physical_protocol}

Locally evaluated neural baselines include DeepJSCC-Q~\citep{tung2022deepjscc}, JCM~\citep{bo2024joint}, SGD-JSCC~\citep{zhang2025semantics}, DiffJSCC~\citep{yang2025diffusion}, SwinJSCC~\citep{yang2024swinjscc}, and MambaJSCC~\citep{wu2025mambajscc} at their native rates.

\subsection{Three-budget system evaluation}
\label{app:three_budget_protocol}
The system rate comparison uses 256, 1,024, or 4,096 complex channel uses for AsymVQ-JSCC, BPG, CoD, and EF-LIC--LDPC under both channels. Its 1,024-use points match the SNR sweep. The supplementary system curves average five channel realizations per image and SNR; CoD retains its three budgets and DeepJSCC-Q its native 1,024-use budget. JCM, SGD-JSCC, DiffJSCC, and the native 272/544-use EF-LIC evaluations also use five realizations per operating point. Metrics average channel realizations within each image, then average equally over images.

\paragraph{Images and reconstruction metrics.}
Our local evaluations use Kodak24, Tecnick100, DIV2K's 100 official validation images, and all 41 CLIC2020 Professional validation images using central $256\times256$ RGB crops without resizing. Reconstructed pixels are clamped to the valid range and rounded to 8-bit RGB before evaluation. PSNR uses RGB values in $[0,1]$. Throughout the main paper and supplement, LPIPS denotes the standard calibrated perceptual distance with an AlexNet backbone~\citep{zhang2018unreasonable}. DISTS measures structural and textural similarity. Dataset means give equal weight to every image after averaging its channel realizations. Unsuccessful digital deliveries remain in these averages.

\paragraph{Channel uses and operating points.}
For both AWGN and block Rayleigh, the displayed SNR sweep uses $B=1{,}024$ complex channel uses per image at $\{0,5,10,15,20\}$~dB. The budget comparison uses $B\in\{256,1{,}024,4{,}096\}$ at 10~dB. With $H=W=256$, the budget ratio is $\rho=B/(3HW)$, giving CBRs $\{1/768,1/192,1/48\}$. A transmitted digital frame occupies its selected budget; an image whose source file cannot fit transmits no frame. The plots use the common budget cap. A wholly infeasible source--budget condition is omitted; when some images fit, all images contribute to its reconstruction mean.

\begin{table}[htbp]
 \centering\small
 \setlength{\tabcolsep}{6pt}
 \caption{\textbf{Physical evaluation settings.} Each AsymVQ-JSCC checkpoint uses $K=M_{\mathrm{QAM}}=256$. The SNR comparison uses the middle budget.}
 \label{tab:physical_budgets}
 \begin{tabular}{cccc}
 \toprule
 Complex-use budget & CBR & AsymVQ-JSCC downsampling & DeepJSCC-Q evaluation\\
 \midrule
 256 & $1/768$ & $f=16$ & ---\\
 1,024 & $1/192$ & $f=8$ & $M=64$\\
 4,096 & $1/48$ & $f=4$ & ---\\
 \bottomrule
 \end{tabular}
\end{table}

\paragraph{Frozen neural models.}
AsymVQ-JSCC uses our development-selected single-scale VQ perceptual family from Appendix~\ref{app:perceptual_adaptation}, with one complex symbol per token. Each checkpoint remains fixed across both channel models, all SNRs, and all four evaluation datasets. DeepJSCC-Q uses a locally trained implementation of the published architecture, with eight output channels and one learned $M=64$ constellation checkpoint at CBR $1/192$. Its training and validation use 10~dB conditioning; physical evaluation holds that input at 10~dB while varying channel noise. Its budget-sweep point is the measured 10~dB result at $B=1{,}024$.

\paragraph{Physical power and noise.}
A held-out training calibration split of independent OpenImage crops supplies power calibration. For each neural checkpoint or digital source/profile, one global scalar normalizes mean transmitted energy per complex use on the fitting training transmissions to one. This scalar remains fixed during development and evaluation on all four datasets. With amplitude scale $\alpha$, the AWGN channel is $\mathbf{y}=\alpha\mathbf{s}+\mathbf{n}$, where $\mathbf{n}\sim\mathcal{CN}(\mathbf{0},N_0\mathbf{I})$ and $N_0=10^{-\gamma/10}$ at reference SNR $\gamma$. Each real noise component has variance $N_0/2$. The receiver removes the fixed amplitude scale before reconstruction or demodulation. No test image is power-normalized in these fixed-calibration comparisons. DiffJSCC retains its official per-frame normalization, as specified below.

\paragraph{Block Rayleigh channel and repeated evaluation.}
For each image and realization, a single $h\sim\mathcal{CN}(0,1)$ multiplies every transmitted symbol: $\mathbf{y}=h\alpha\mathbf{s}+\mathbf{n}$. The same $h$ is reused across SNRs, methods, and budgets for that image and realization. Both channel models use $N_0=10^{-\gamma/10}$, with real and imaginary noise variances $N_0/2$. Under ideal receiver CSI, ZF equalization gives $\mathbf{z}=\mathbf{y}/(h\alpha)$; its complex noise variance is $N_0/(\alpha^2|h|^2)$. Digital demodulation uses this equalized variance. The training calibration $\alpha$ stays fixed, and the ideal-CSI setting uses no pilots or pilot channel uses. For each image, realization, and SNR, the repeated AsymVQ-JSCC, BPG, and EF-LIC evaluations share the corresponding prefix of one 4,096-symbol standard complex noise tensor. CoD and DeepJSCC-Q use the same standardized-noise schedule, with frozen weights, source/profile choices, and training-set calibration. Rayleigh held-out development selection uses one realization per image; each final dataset uses five. Metrics average these five outcomes within each image before equal-weight averaging over images. All fading samples and failed deliveries enter the means; power calibration stays fixed during testing.

\paragraph{Source rate and channel-profile selection.}
The digital links combine BPG or the official One-step CoD source codec with QAM and 5G LDPC. The common 11-profile family uses QPSK, 16-QAM, 64-QAM, and 256-QAM at target code rates $1/2$ and $3/4$, plus QPSK at $1/4$ and $1/3$ and 16-QAM at $2/3$. Byte alignment determines the realized information length. BPG selects the smallest QP in $\{0,\ldots,51\}$ whose complete file fits the profile for each image. One-step CoD uses the released one-step checkpoints at nominal source rates 0.0039, 0.0312, and 0.1250~bpp; their $256\times256$ source files contain 36, 260, and 1,028 bytes, including the codec's four-byte dimension header. For each budget and SNR, mean delivered RGB8 PSNR on 128 development images selects one BPG channel profile or one CoD source-rate/channel-profile pair. Selections are performed separately for AWGN and Rayleigh on held-out development, then frozen across all four evaluation datasets and shared by PSNR, LPIPS, and DISTS. The highest CoD source rate cannot fit any $B=1{,}024$ profile, so that selector uses the two lower rates.

\paragraph{EF-LIC source and profile selection.}
The system EF-LIC--LDPC baseline uses the official checkpoint and one development-selected source/profile pair per channel and SNR. On the held-out development set, source resolution, token-stream mode, and modulation/coding profile (spanning QPSK to 256-QAM across 5G LDPC code rates) are jointly selected to optimize end-to-end reconstruction quality for each target channel and SNR, then frozen across all four evaluation datasets and shared across all metrics. The RD evaluation applies each channel's development-selection rule above at 256, 1,024, and 4,096 uses. SNR and RD plots share the measured 1,024-use point at 10~dB. Native-file accounting is in Table~\ref{tab:ef_digital_accounting}; its smallest 2,416-bit frame exceeds the maximum 1,632-bit information capacity at 272 uses.

\paragraph{Link and source adaptation available to digital baselines.}
AsymVQ-JSCC uses a single frozen checkpoint per rate across SNRs and channels, without transmitter-side CSI or SNR feedback. The separated digital comparators can instead choose a modulation/coding profile for each reference SNR and channel law on held-out development images. BPG additionally chooses the finest fitting quantization parameter for each test image. EF-LIC can select antialiased bicubic source downsampling when native-resolution files exceed the frame capacity. These adaptations give the digital links access to channel-condition-specific operating points and source-rate fitting; the resulting reconstruction quality is evaluated on the same RGB256 targets.

\paragraph{Framing, coding, and failed deliveries.}
The communication frame contains the complete source file, 16-bit fields for byte length, height, and width, and a 32-bit frame CRC: 80 bits beyond the source file. Zero padding fills the available information positions. Aggregate information lengths above 8,448 bits are split into legal 5G LDPC blocks, with a 24-bit CRC24B in each segmented block. These CRCs, parity bits, and padding all count within the same complex-use budget. QAM soft demodulation feeds an LDPC decoder with 20 iterations. Successful delivery requires valid frame fields, all required CRCs, and exact recovery of the original file bytes. If no source file fits, or delivery fails, the reconstruction is a constant RGB value of 128. Its measured distortion enters the same dataset average as successful reconstructions, retaining all Rayleigh realizations.

\paragraph{EF-LIC source resolution.}
The EF-LIC baselines in Figures~\ref{fig:results_compact} and~\ref{fig:system_rd} use the development-selection protocol above. Input reduction uses antialiased bicubic interpolation; decoded images are bicubically resized to $256\times256$ before computing all metrics.

\subsection{Repeated native-rate and fixed-configuration evaluations}
\label{app:repeated_native_protocol}
\label{app:baseline_coverage_v6}
All locally evaluated models use the four central-RGB256 datasets, the reference SNR convention above, and image-weighted aggregation. Model-specific training, power, and image-output conventions follow.

\paragraph{Native 4,096-use models.}
Each single-scale $f=4$ model sends its 4,096 tokens once, giving CBR $1/48$. These models use the common block-Rayleigh channel and ideal-CSI ZF receiver defined above. The single-scale source models use Kodak for source-codec validation; their channel adaptations are selected on the independent 128-image development set. Kodak therefore measures transfer of these adapted models.

\paragraph{Measured MambaJSCC and SwinJSCC operating points.}
\label{app:literature_rd}
SwinJSCC~\citep{yang2024swinjscc} and MambaJSCC~\citep{wu2025mambajscc} are measured at 4,096 complex uses and 10~dB on all four central-RGB256 datasets with five channel realizations per image. SwinJSCC uses channel-adapted checkpoints frozen on held-out development. MambaJSCC uses its frozen AWGN checkpoint for AWGN and the official LPIPS-trained checkpoint for Rayleigh; PSNR, LPIPS, and DISTS use the same checkpoint outputs within each channel. Evaluation uses frozen training-set power calibration, the common block-Rayleigh and ideal-CSI equalization protocol, and RGB8 outputs. RD figures show these native operating points.

\paragraph{Digital spatial JCM adaptation.}
JCM-adapted~\citep{bo2024joint} is our spatial $f=8$ reconstruction adaptation with hard-Gumbel 64-QAM source decisions and its own digital decoder, using locally trained weights. A DEV-selected analog initialization precedes 20,000 digital MSE updates; held-out development mean PSNR selects the fixed digital checkpoint. Each $32\times32$ symbol grid uses 1,024 complex transmissions without repetition or FEC. One fixed digital source draw per image is reused across SNRs and channel realizations. Evaluation follows the common RGB256/RGB8 metrics and block-Rayleigh channel, with five channel realizations and its frozen training-set amplitude scale. The decoder retains the normalized physical-IQ coordinates used in its training; no test-image power normalization is applied.

\paragraph{SGD-JSCC at its complete native rate.}
SGD-JSCC~\citep{zhang2025semantics} is a higher-budget reference in Appendix~\ref{app:system_runtime}. Its official models send 8,192 latent and 1,664 edge symbols per RGB256 image: 9,856 complex uses (CBR $77/1536$), without truncation, repetition, or source-derived text. The frozen training-set power multiplier is $0.5$ (amplitude $\simeq0.7071$). Native-length AWGN or block-Rayleigh noise uses $N_0=10^{-\gamma/10}$ and ideal-CSI equalization, independently of the 4,096-symbol noise frames. The receiver retains nominal-SNR conditioning and 100 diffusion steps. Evaluation uses five draws at 10~dB on all four datasets, clamping and rounding outputs to RGB8 before metrics.

\paragraph{DiffJSCC with its official power and image pipeline.}
DiffJSCC~\citep{yang2025diffusion} retains the published checkpoints and 100-step AWGN configuration. The rate comparison uses 10~dB. The shared RGB256 crop is internally resized to $512\times512$ using the official preprocessing. The two complete native latents use 2,048 and 8,192 complex symbols, giving external-input CBRs $1/96$ and $1/24$; the corresponding internal-$512$ ratios are $1/384$ and $1/96$. The official transmitter normalizes each frame to unit mean complex power (marked $\dagger$ in the system plots), providing per-image power adaptation, and AWGN has variance $N_0=10^{-\gamma/10}$. Receiver-side BLIP2 derives its caption from the channel-decoded image; no source caption is supplied. We retain the author's RGB8 truncation, unpadding, and LANCZOS reduction to RGB256 before the shared reconstruction metrics. Each rate covers all four datasets at 10~dB with five realizations. This AWGN cohort retains a separate power and output protocol.

\paragraph{Native EF rates.}
The two native EF adaptations transmit all active source and hyperprior tokens once: 272 uses in compact mode and 544 in extended mode, giving CBRs $17/12288$ and $17/6144$. For each token-stream mode, stream-wise mapper--receiver pairs are initialized on the pretrained EF-LIC representations and adapted on the training split, with the operating checkpoint selected on the held-out development set. Evaluation uses native single-use noise, without repetition or FEC, and fixed training-set calibration. Both checkpoints are selected by mean perceptual validation score across AWGN and Rayleigh at 10~dB. For the 272-use comparison in Appendix~\ref{app:ef_native_paired}, CoD--LDPC selects its source/profile settings on development data. Framing, parity, and padding count within the budget, and all unsuccessful deliveries remain in the averages.

\clearpage
\section{System Comparisons across SNR and Native Budget}
\label{app:system_curves}\label{app:modern_native_snr}\label{app:native4096}
Figures~\ref{fig:system_qual_awgn} and~\ref{fig:system_qual_rayleigh} compare texture and structure at CBR $1/192$. The subsequent matrices report LPIPS, DISTS, and PSNR over four complete test sets, covering 0--20~dB at 1,024 uses and channel budgets up to 4,096 uses (CBR $1/48$) at 10~dB.

\paragraph{Visual comparison protocol.}
CLIC~029 and DIV2K~030 compare foliage, rock texture, and facade structure using identical source crops and source-selected $40\times40$ regions enlarged $3\times$. Metrics cover the complete crops. The main-system $K=256$, $f=8$ checkpoint remains fixed across images, SNRs, and channels; comparators retain the selections in Appendix~\ref{app:physical_protocol}. All measured digital delivery failures remain in the quantitative means.

\begin{center}\begin{minipage}{\linewidth}\centering
\includegraphics[width=.88\linewidth]{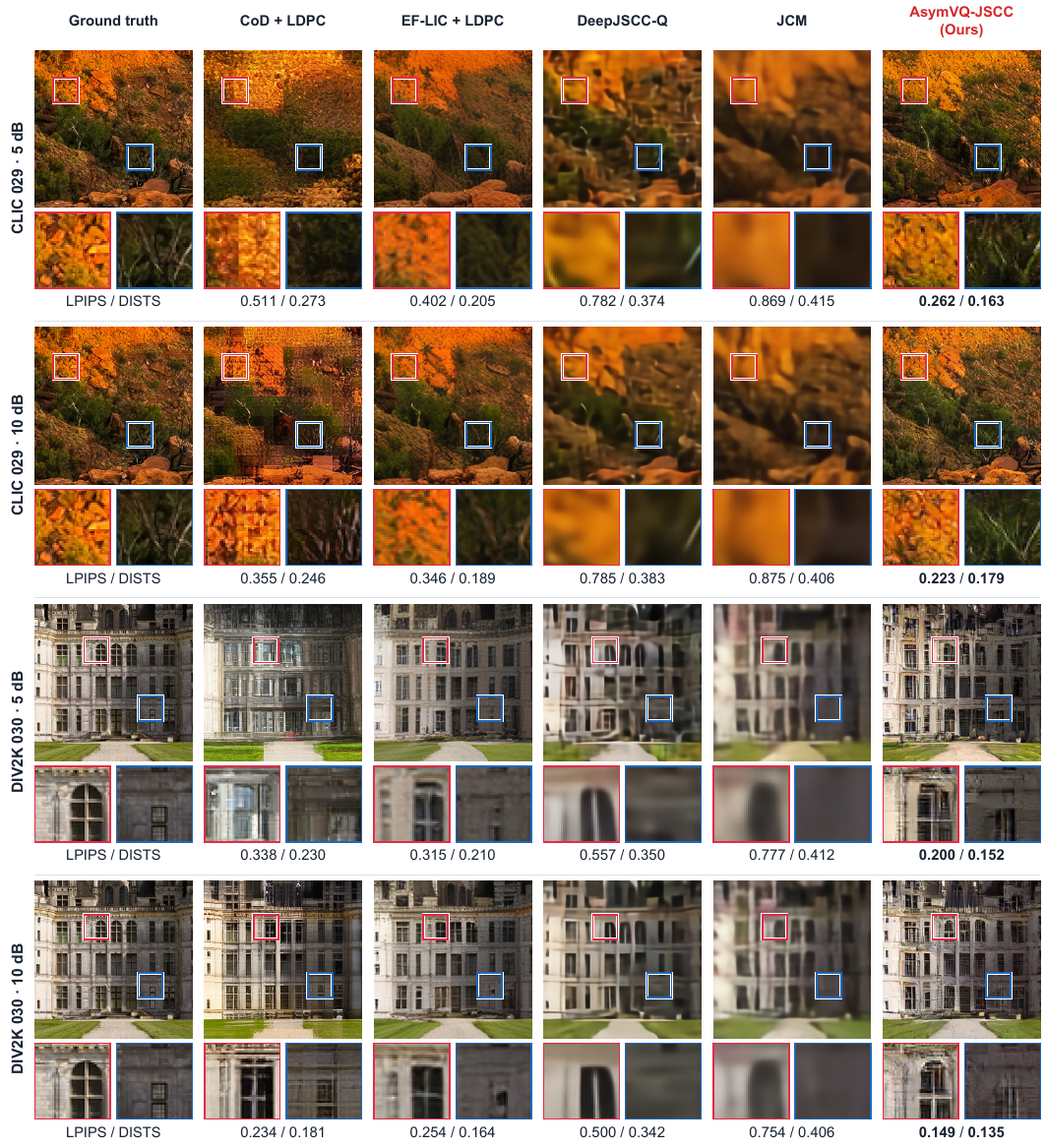}
\captionof{figure}{\textbf{System-level AWGN reconstruction at CBR $1/192$.} CLIC~029 and DIV2K~030 at 5 and 10~dB. The six columns share the same central RGB256 crops and source-selected local regions; bold marks the lowest displayed LPIPS and DISTS.}
\label{fig:system_qual_awgn}
\end{minipage}\end{center}

\begin{center}\begin{minipage}{\linewidth}\centering
\includegraphics[width=\linewidth]{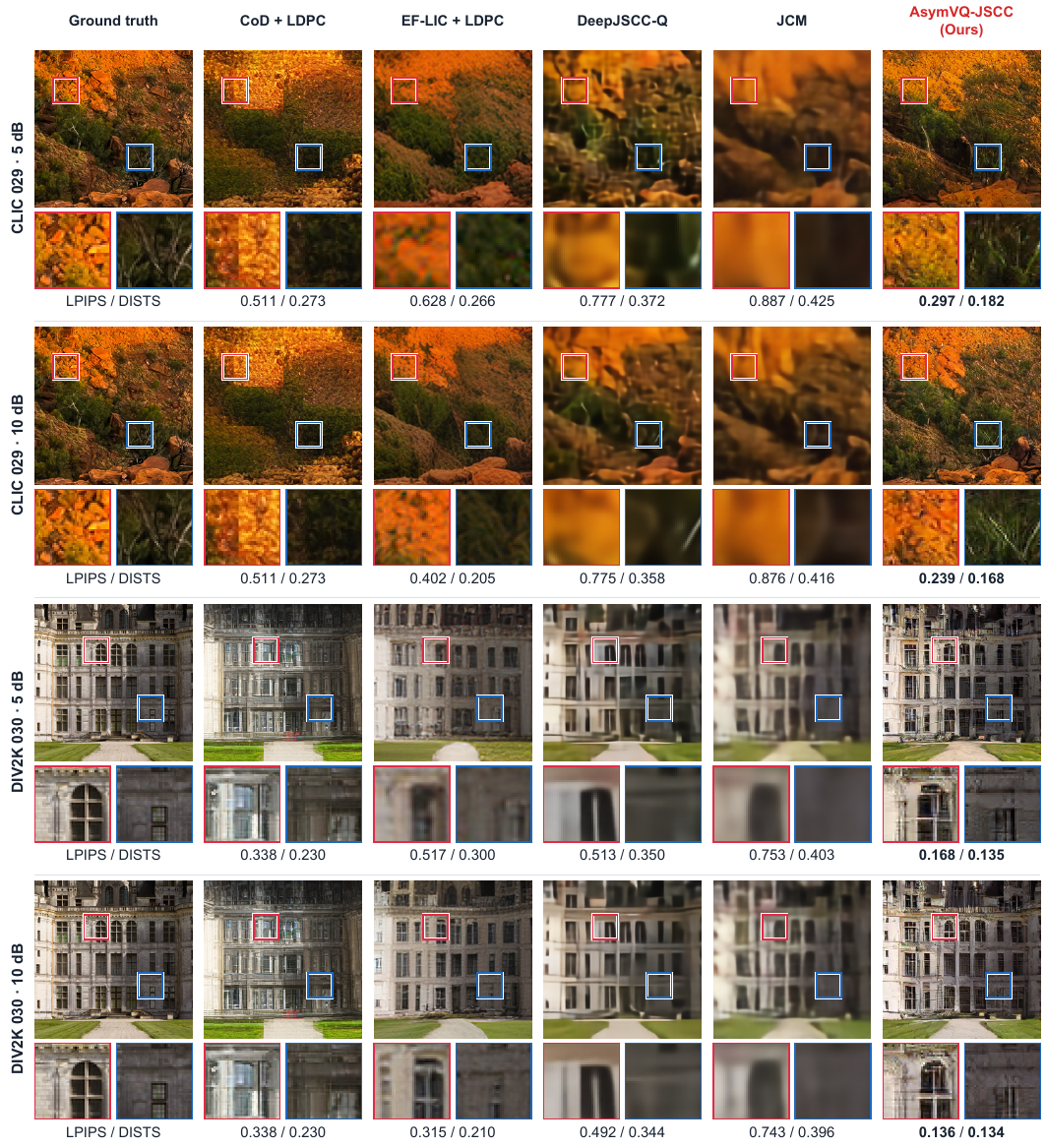}
\captionof{figure}{\textbf{System-level block-Rayleigh reconstruction at CBR $1/192$.} The sources, regions, and frozen AsymVQ-JSCC checkpoint match Figure~\ref{fig:system_qual_awgn}. Receiver CSI and reference SNR follow Appendix~\ref{app:physical_protocol}.}
\label{fig:system_qual_rayleigh}
\end{minipage}\end{center}

\paragraph{Perceptual quality and pixel reconstruction.}
Figures~\ref{fig:system_snr_metrics_awgn}--\ref{fig:system_rd_metrics_rayleigh} show the measured perception--distortion tradeoff. MSE-oriented DeepJSCC-Q can attain higher AWGN PSNR, while Figures~\ref{fig:system_qual_awgn}--\ref{fig:system_qual_rayleigh} reveal smoothed texture and the LPIPS/DISTS curves favor perceptual reconstruction. We therefore report all three metrics together. SNR sweeps fix CBR at $1/192$; rate sweeps span the measured budgets up to CBR $1/48$.

\begin{center}\begin{minipage}{\linewidth}\centering
\includegraphics[width=\linewidth]{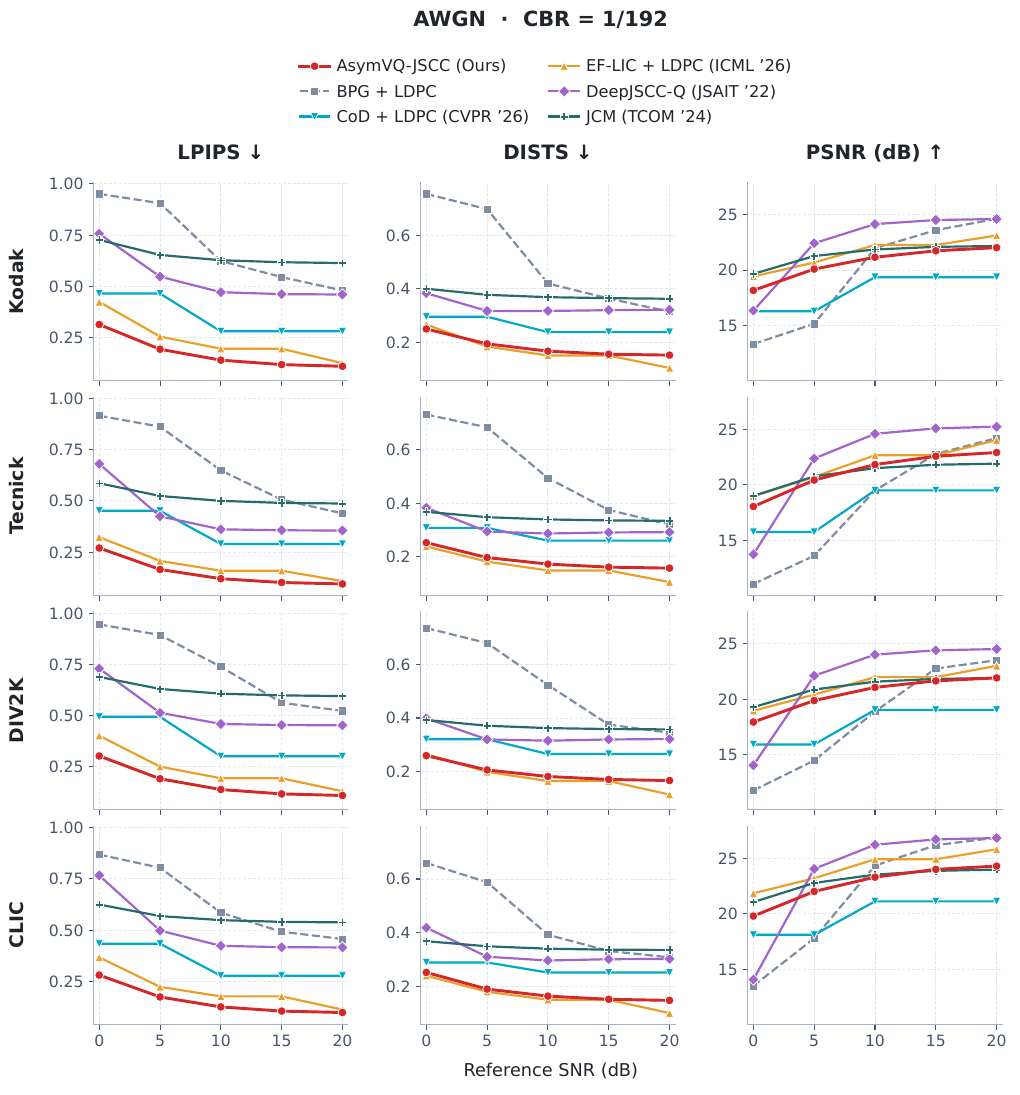}
\captionof{figure}{\textbf{SNR sweep at CBR $1/192$ under AWGN.} Rows show Kodak, Tecnick, DIV2K, and CLIC; columns show LPIPS, DISTS, and PSNR. All dataset means include the complete evaluation cohorts.}
\label{fig:system_snr_metrics_awgn}
\label{fig:system_snr_psnr}
\end{minipage}\end{center}

\begin{center}\begin{minipage}{\linewidth}\centering
\includegraphics[width=\linewidth]{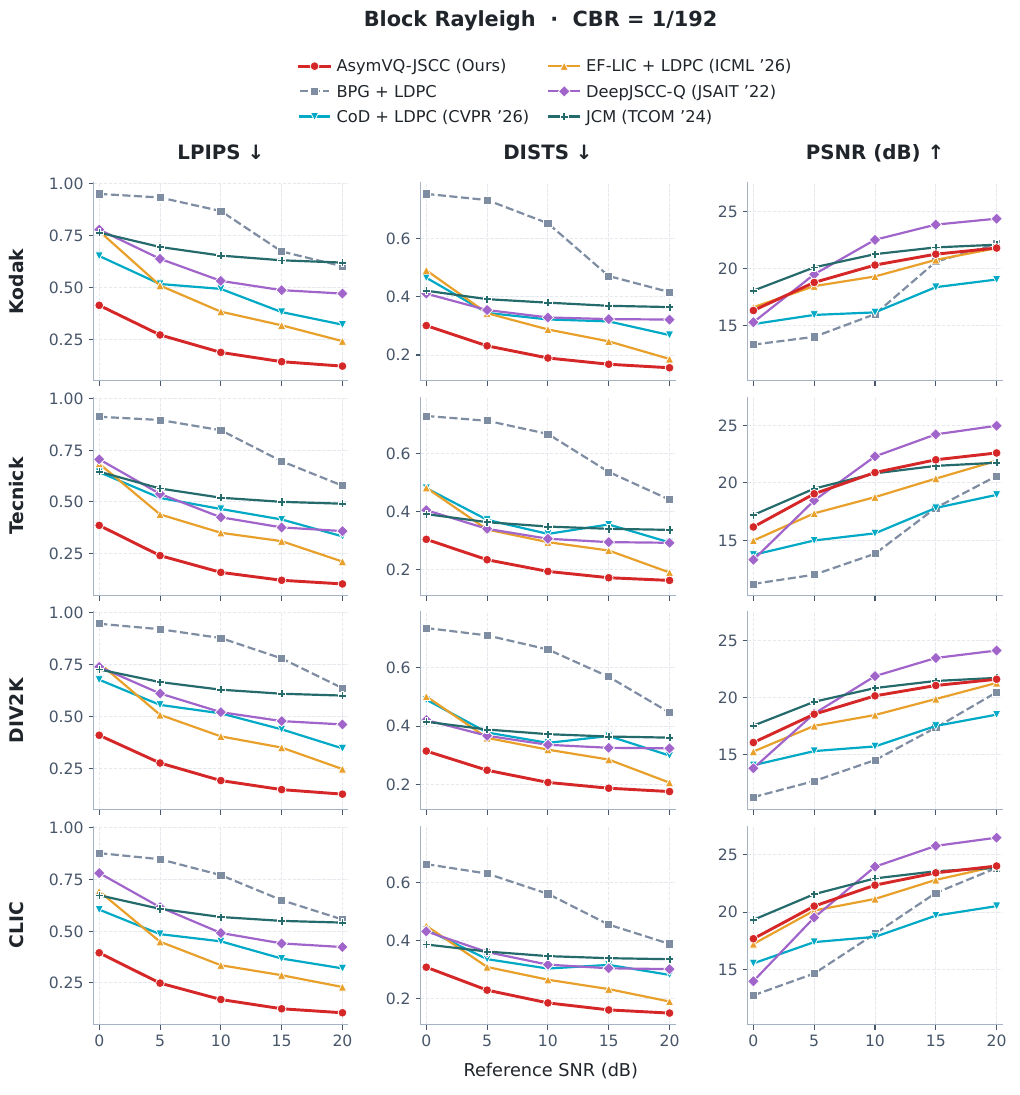}
\captionof{figure}{\textbf{SNR sweep at CBR $1/192$ under block Rayleigh fading.} Rows show Kodak, Tecnick, DIV2K, and CLIC; columns show LPIPS, DISTS, and PSNR. All dataset means include the complete evaluation cohorts.}
\label{fig:system_snr_metrics_rayleigh}
\end{minipage}\end{center}

\begin{center}\begin{minipage}{\linewidth}\centering
\includegraphics[width=\linewidth]{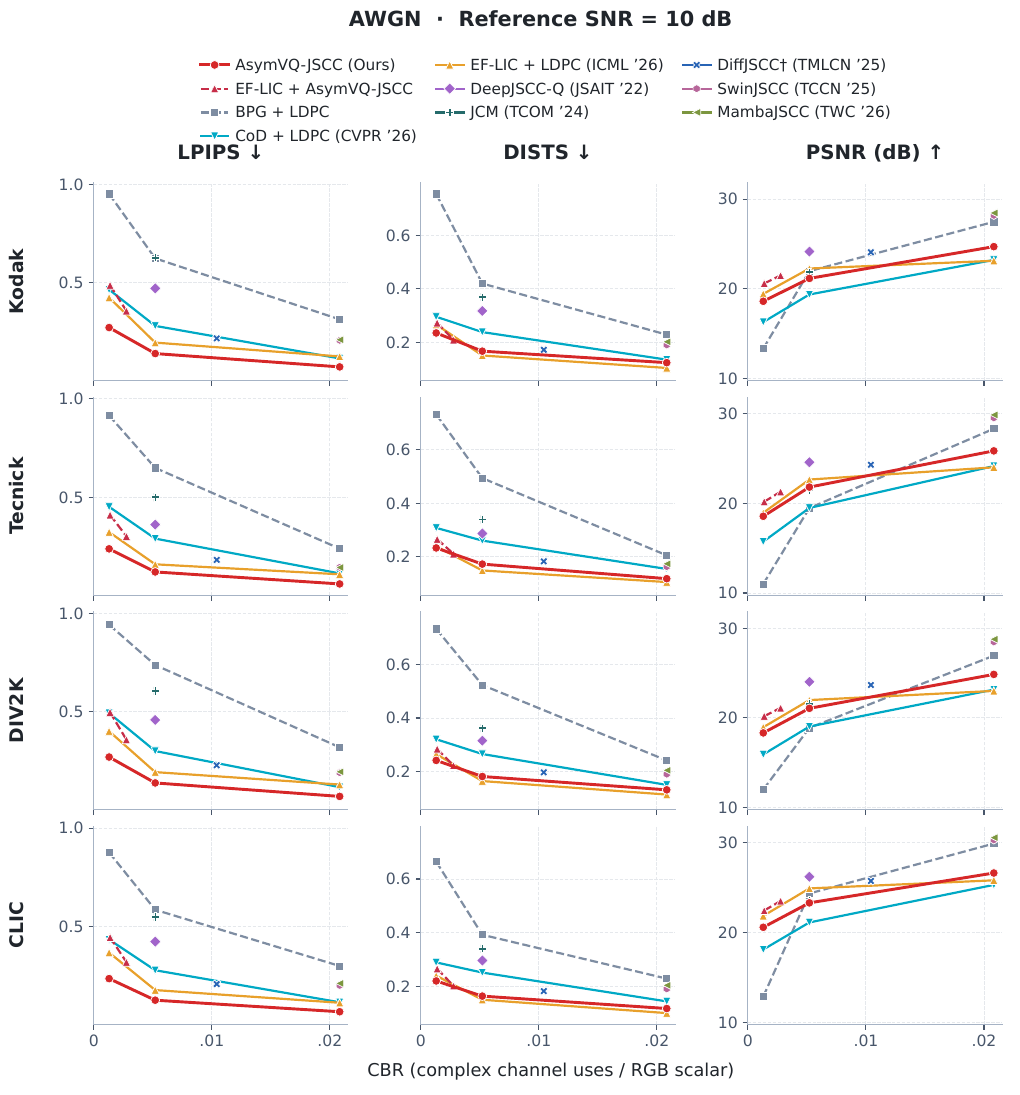}
\captionof{figure}{\textbf{Rate sweep at 10~dB, up to CBR $1/48$ under AWGN.} Rows show Kodak, Tecnick, DIV2K, and CLIC; columns show LPIPS, DISTS, and PSNR. All dataset means include the complete evaluation cohorts. DiffJSCC follows its official per-frame power protocol; other models use fixed training-set calibration.}
\label{fig:system_rd_metrics_awgn}
\label{fig:system_rd_psnr}
\end{minipage}\end{center}

\begin{center}\begin{minipage}{\linewidth}\centering
\includegraphics[width=\linewidth]{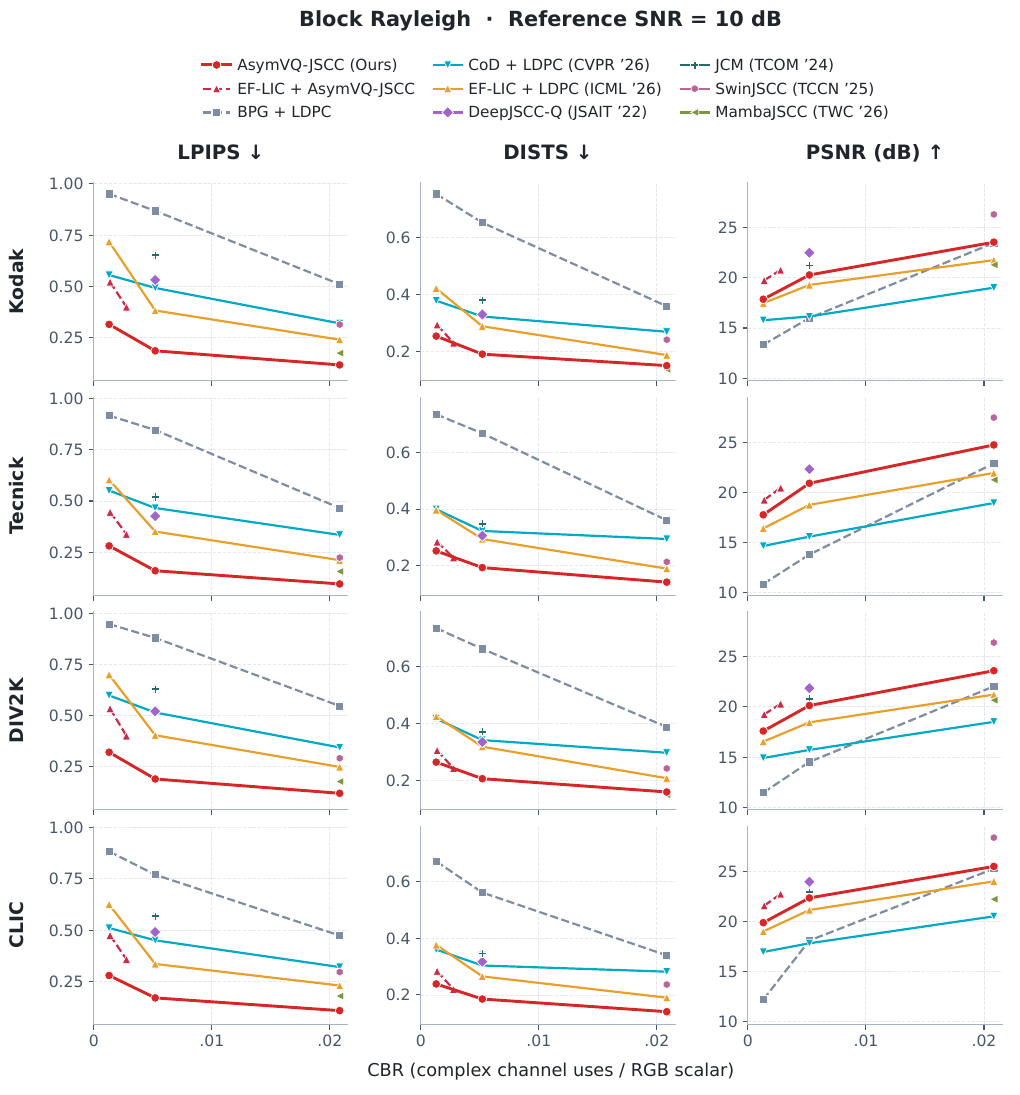}
\captionof{figure}{\textbf{Rate sweep at 10~dB, up to CBR $1/48$ under block Rayleigh fading.} Rows show Kodak, Tecnick, DIV2K, and CLIC; columns show LPIPS, DISTS, and PSNR. All dataset means include the complete evaluation cohorts.}
\label{fig:system_rd_metrics_rayleigh}
\end{minipage}\end{center}

\subsection{Native RGB256 Transmission at 272 Channel Uses}
\label{app:ef_native_paired}
The compact native EF-LIC file contains 2,336 source bits and an 80-bit frame header, totaling 2,416 bits (Table~\ref{tab:ef_digital_accounting}). At 272 channel uses, the highest information capacity in the measured modulation/coding pool is 1,632 bits. Native EF-LIC+LDPC therefore cannot transmit a complete frame at this budget, at any SNR. Source downsampling changes this operating point and is treated separately in the system curves.

The same capacity test also exposes a source-rate limit for BPG. Checking every QP from 0 to 51, including the frame header, leaves 20/24 Kodak, 83/100 Tecnick, 77/100 DIV2K, and 26/41 CLIC images without a fitting file. Thus at least 206/265 images (77.7\%) are already frame-infeasible before channel noise; fading can only add delivery failures. This is a source-feasibility bound, independent of the selected modulation/coding profile.

\begin{table}[htbp]
 \centering\small
 \setlength{\tabcolsep}{6pt}
 \caption{\textbf{Native EF-LIC source-file accounting.} Both modes retain the common $256\times256$ source crop. The 80-bit frame header includes dimensions, file length, and CRC; channel coding and padding additionally occupy the selected complex-use budget.}
 \label{tab:ef_digital_accounting}
 \begin{tabular}{crrr}
 \toprule
 Token-stream mode & Source bytes & Source bits & Framed bits\\
 \midrule
 Compact & 292 & 2,336 & 2,416\\
 Extended & 584 & 4,672 & 4,752\\
 \bottomrule
 \end{tabular}
\end{table}

The native EF-LIC interface sends all active source and hyperprior tokens in 272 complex symbols. Table~\ref{tab:ef_native_272_compact} compares it with CoD+LDPC under block Rayleigh fading. Every image and failed digital delivery remains in the averages.
\begin{table}[htbp]\centering\small
\caption{\textbf{Reconstruction at 272 uses under block Rayleigh fading.} Image-weighted means over Kodak, Tecnick, DIV2K, and CLIC (265 images total), with five realizations per image. Native EF-LIC+LDPC is frame-infeasible throughout.}
\label{tab:ef_native_272_compact}
\begin{tabular}{rrrrrrr}\toprule
&\multicolumn{3}{c}{CoD + LDPC}&\multicolumn{3}{c}{EF-LIC + AsymVQ-JSCC (Ours)}\\
\cmidrule(lr){2-4}\cmidrule(lr){5-7}
SNR & PSNR $\uparrow$ & LPIPS $\downarrow$ & DISTS $\downarrow$ & PSNR $\uparrow$ & LPIPS $\downarrow$ & DISTS $\downarrow$\\\midrule
0 & 11.70 & 0.890 & 0.695 & \textbf{16.01} & \textbf{0.631} & \textbf{0.365}\\

5 & 13.56 & 0.721 & 0.540 & \textbf{18.04} & \textbf{0.554} & \textbf{0.327}\\

10 & 15.21 & 0.562 & 0.397 & \textbf{19.66} & \textbf{0.491} & \textbf{0.293}\\

15 & 15.87 & 0.499 & 0.340 & \textbf{20.71} & \textbf{0.449} & \textbf{0.270}\\

20 & 16.12 & 0.477 & 0.319 & \textbf{21.29} & \textbf{0.427} & \textbf{0.259}\\
\bottomrule\end{tabular}\end{table}

\FloatBarrier
\section{Additional Single-Scale Evaluation and Design Studies}
\label{app:evaluation_protocols}

\subsection{Physical Constellations and Source Geometry}
\label{app:constellation_geometry}
\begin{figure}[htbp]\centering
\includegraphics[width=\linewidth]{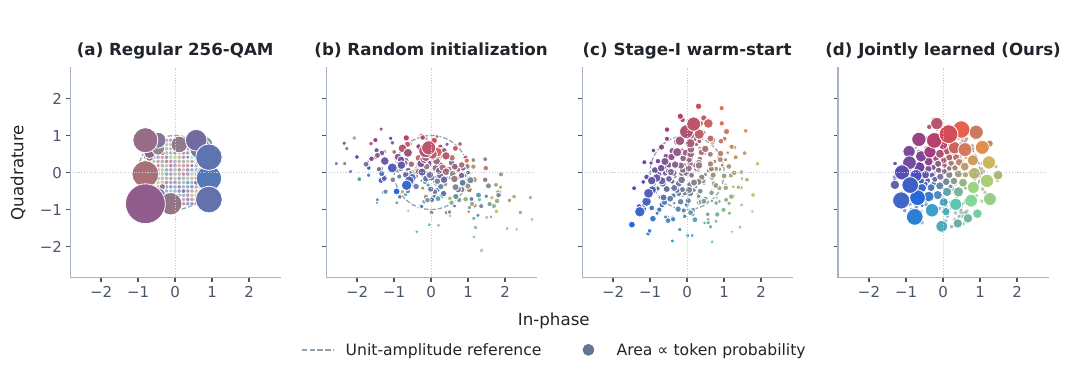}
\caption{\textbf{Physical alphabets with fixed source-codebook colors.} All panels contain 256 symbols and share axis limits; faint point markers keep infrequent symbols visible beneath the probability-scaled dots. Colors use the common initial source codebook in every panel. Marker areas use each recorded prior: the regular-QAM endpoint, the common initialization, the Stage-I endpoint, and the jointly optimized endpoint, respectively. Coordinates precede the fixed evaluation power scale.}
\label{fig:constellation_study}
\end{figure}

Figure~\ref{fig:constellation_study} shows the actual 256-point physical alphabets used in the matched component study below. Colors encode two principal components of the common initial four-dimensional source codebook and remain attached to token indices across panels. Marker area is proportional to the recorded empirical token probability. Regular QAM uses row-major token assignment; the random reference is the initialization of the no-Stage-I arm. The last two panels show the full method after its Stage-I warm-start and after joint perceptual optimization. This comparison separates the initial source-dependent geometry from its subsequent adaptation with reconstruction.

The regular grid places dissimilar source-codebook colors next to one another, whereas source projection organizes the physical alphabet around the existing codebook geometry. Joint training further changes the positions and usage probabilities while retaining one physical symbol per source token. The component study below measures the reconstruction effect of these geometry and receiver choices.

\FloatBarrier
\subsection{Matched Single-Scale Component Study}
\label{app:additional_metrics}
Five $K=256$, $f=8$ routes isolate geometry, initialization, clean-view supervision, and reception at 1,024 complex uses (CBR $1/192$). All routes share the pretrained source, single-device batch size one, identical image/noise sequences, integer AWGN SNRs from 0 to 20~dB, and a fixed final step after 50,000 joint and 2,000 refinement updates. This common budget isolates mechanism differences. The main-system family instead retains its original multi-GPU training (effective batch size four for the reference model), SNRs over $[0,25]$~dB, and held-out checkpoint selection (Appendix~\ref{app:training_details}), explaining its distinct operating-point baseline.

\paragraph{Shared objective and optimization.}
The image objective uses MSE, calibrated AlexNet LPIPS with weight 1, and a hinge PatchGAN generator loss with weight 0.1 on the noisy and clean views. The final 2k updates add DISTS with weight 0.1. Source-VQ, nearest-neighbor spacing, and the configured PAPR penalty complete the objective. Only the no-clean-view arm sets $w_c=0$. Batch size is one; Adam uses $(\beta_1,\beta_2)=(0.5,0.9)$, with learning rates $5\!\times\!10^{-5}$ for the source and discriminator, $10^{-5}$ for the learned transmitter, and $10^{-4}$ for the receiver. Adversarial updates begin after 1k joint steps.

Learned mappings use 5k Stage-I geometry updates and continuous receivers use 1k noiseless receiver-warmup updates, except for the arm that explicitly removes both stages. In these controlled runs, Stage I combines soft-confusion distortion at temperature 0.25 with the nearest-neighbor and uniform-PAPR terms used in joint training. Transmitter and receiver weights start from the same seeded Gaussian initialization. The regular-QAM arms retain a fixed row-major 256-QAM alphabet. Continuous arms use hard-forward, soft-backward source assignment at temperature 0.25; the hard-receiver control uses exact nearest-symbol/codeword lookup and a source-latent straight-through gradient. Every arm trains its source and decoder during the joint stage.

\paragraph{Evaluation.}
All 100 Tecnick central RGB256 crops use paired AWGN and block-Rayleigh observations at $\{0,5,10,15,20\}$~dB, with five draws per image and SNR. Metrics are computed on rounded RGB8 outputs. Each endpoint uses a scalar fitted on the same held-out training calibration split and held fixed across test images, SNRs, and channels. Table~\ref{tab:component_study} reports the 10~dB operating point and equal-weight SNR averages.

\begin{table}[htbp]\centering\small
\caption{\textbf{Component controls under a common perceptual-training budget.} Each route follows the common perceptual schedule from the same pretrained source. One training seed per configuration; 100 Tecnick crops and five channel draws per image and SNR. Each mean weights the five SNRs equally. Bold marks the measured best within each channel panel.}
\label{tab:component_study}
\begin{tabular*}{\linewidth}{@{\extracolsep{\fill}}lrrrrrr@{}}\toprule
&\multicolumn{3}{c}{10~dB}&\multicolumn{3}{c}{Mean over 0--20~dB}\\
\cmidrule(lr){2-4}\cmidrule(lr){5-7}
Configuration & PSNR $\uparrow$ & LPIPS $\downarrow$ & DISTS $\downarrow$ & PSNR $\uparrow$ & LPIPS $\downarrow$ & DISTS $\downarrow$\\\midrule
\multicolumn{7}{l}{\textit{AWGN}}\\
Full AsymVQ-JSCC (Ours) & \textbf{20.98} & \textbf{0.1456} & \textbf{0.1966} & \textbf{20.42} & \textbf{0.1802} & \textbf{0.2117}\\
Without Stage-I and receiver warmup & 20.80 & 0.1505 & 0.1997 & 20.24 & 0.1830 & 0.2145\\
Without clean-view anchor & 20.39 & 0.1653 & 0.2076 & 19.88 & 0.1945 & 0.2198\\
Regular QAM + continuous receiver & 19.17 & 0.2461 & 0.2454 & 18.65 & 0.2736 & 0.2576\\
Regular QAM + hard lookup & 14.56 & 0.4558 & 0.3398 & 14.67 & 0.4315 & 0.3385\\
\midrule
\multicolumn{7}{l}{\textit{Block Rayleigh}}\\
Full AsymVQ-JSCC (Ours) & \textbf{20.19} & \textbf{0.1889} & \textbf{0.2154} & \textbf{19.46} & \textbf{0.2309} & \textbf{0.2339}\\
Without Stage-I and receiver warmup & 20.01 & 0.1918 & 0.2189 & 19.28 & 0.2341 & 0.2379\\
Without clean-view anchor & 19.70 & 0.2015 & 0.2227 & 19.03 & 0.2406 & 0.2394\\
Regular QAM + continuous receiver & 18.46 & 0.2816 & 0.2614 & 17.86 & 0.3132 & 0.2757\\
Regular QAM + hard lookup & 13.77 & 0.4689 & 0.3548 & 13.97 & 0.4496 & 0.3526\\
\bottomrule\end{tabular*}\end{table}

\paragraph{Learned geometry and clean-view reconstruction.}
At 10~dB AWGN, the learned geometry with continuous reception improves PSNR by 1.82~dB and reduces LPIPS from 0.2461 to 0.1456 relative to regular QAM with the same receiver class. At 20~dB, clean-view supervision raises PSNR from 20.90 to 21.64~dB and reduces LPIPS/DISTS from 0.1480/0.2007 to 0.1227/0.1853. These comparisons connect source-aware geometry to perceptual recovery and the clean view to fidelity as channel noise diminishes.

\begin{figure}[htbp]\centering
\includegraphics[width=0.94\linewidth]{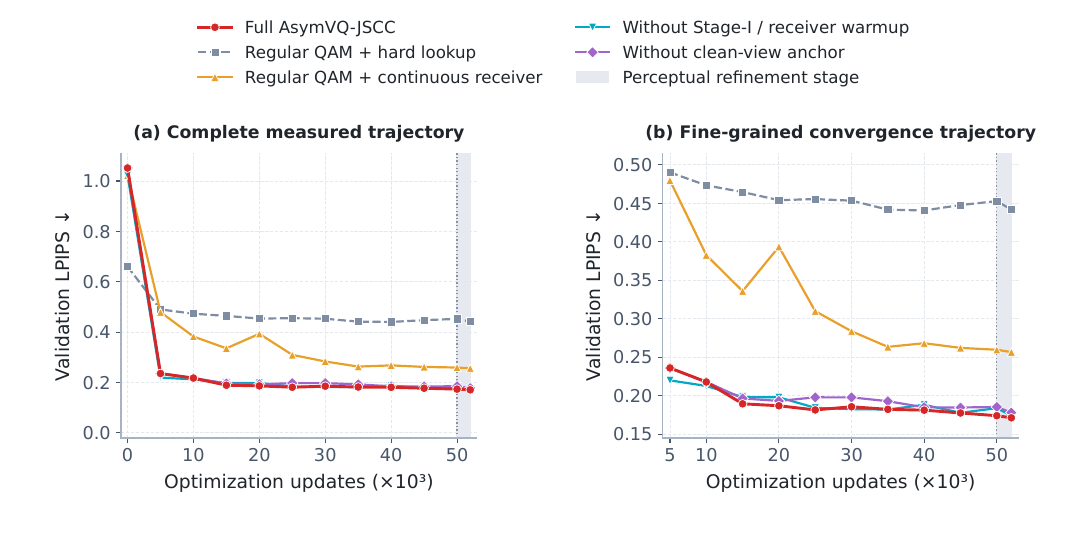}
\caption{\textbf{Validation trajectories for the five component controls.} Mean LPIPS on 24 held-out OpenImage crops and the same five AWGN SNRs, recorded at initialization, at regular validation intervals, and after perceptual refinement. The right panel enlarges the later trajectory; shading denotes the perceptual refinement stage. Lines join measured values without smoothing. The validation set is excluded from training; all final checkpoints use the common fixed schedule.}
\label{fig:component_convergence}
\end{figure}

Under the identical optimization budget, Stage-I initialization and receiver warmup improve all six SNR-averaged AWGN and Rayleigh metrics, including mean PSNR gains of 0.17 and 0.18~dB, respectively. Figure~\ref{fig:component_convergence} shows rapid early perceptual improvement and sustained low validation error along the full optimization trajectory.

\clearpage
\subsection{Sensitivity to Representation and Mapping Choices}
\label{app:design_sensitivity}
All studies evaluate the complete Tecnick100 central-RGB256 cohort using rounded RGB8 metrics, the same fixed training-calibration split, five paired AWGN and block-Rayleigh realizations per image, and SNRs $\{0,5,10,15,20\}$~dB. Cardinality uses the common initialization and fixed optimization schedule of Appendix~\ref{app:additional_metrics}. The architecture and PAPR comparisons evaluate the multi-GPU reference checkpoint families trained over $[0,25]$~dB under the joint perceptual schedule of Appendix~\ref{app:training_details}, retaining every specified configuration and its frozen weights before evaluation. The means below average the five SNRs equally within each channel.

\paragraph{Vocabulary and constellation cardinality.}
Six models vary $K=M\in\{64,128,256,512,1024,2048\}$ at fixed $f=8$ and CBR $1/192$. The $K=256$ model retains the pretrained source codebook; other cardinalities use seeded mini-batch $k$-means on the same train-only latent pool, followed by the shared training stages. One physical symbol is sent per source token, so increasing the alphabet changes the geometry and source representation while preserving the channel-use budget.
The SNR-averaged LPIPS minimum occurs at $K=1024$ (0.1724); the highest mean PSNR occurs at $K=512$ (20.71~dB). Figure~\ref{fig:ablation_cardinality} shows the complete measured tradeoff. Because increasing $K$ beyond 256 yields marginal perceptual gains ($<0.008$ in mean LPIPS) while increasing codebook lookup and pairwise separation overhead, $K=256$ provides a compact, near-saturated default.

\begin{center}\begin{minipage}{\linewidth}\centering
\includegraphics[width=\linewidth]{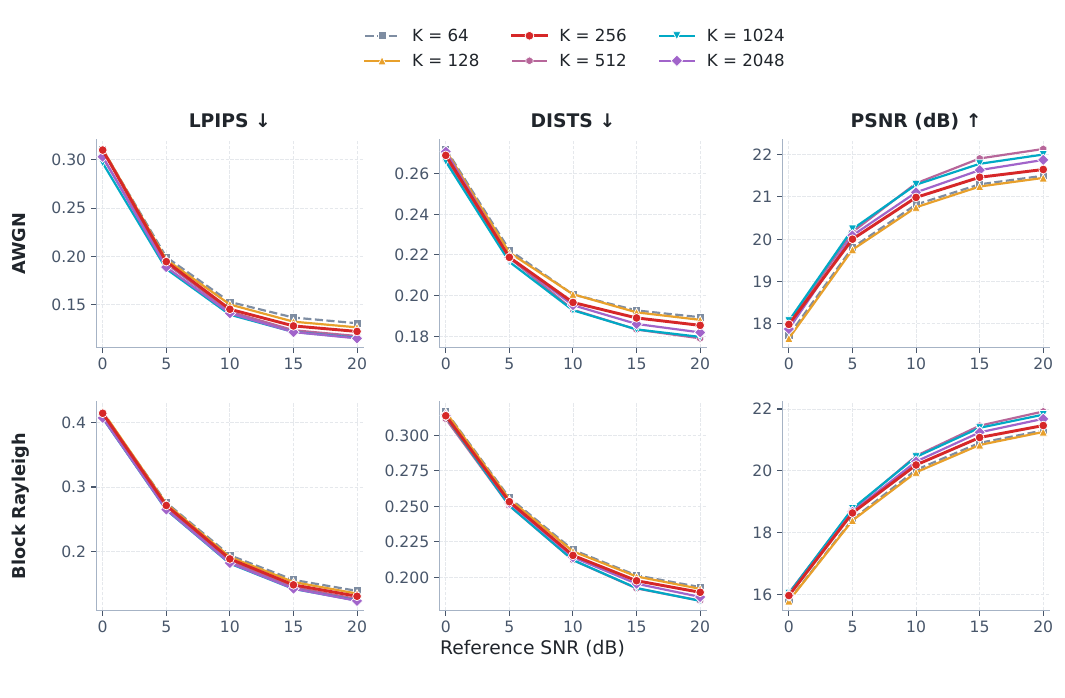}
\captionof{figure}{\textbf{Alphabet cardinality at fixed CBR $1/192$.} Rows show AWGN and block Rayleigh; columns show LPIPS, DISTS, and PSNR on the same Tecnick100 RGB256 crops, with five realizations per image and SNR.}
\label{fig:ablation_cardinality}
\end{minipage}\end{center}
\Needspace{480pt}
\paragraph{Linear and nonlinear interface architectures.}
At $K=M=256$, we compare an affine $4\!\rightarrow\!2$ transmitter and affine $2\!\rightarrow\!4$ receiver with paired $4\!\rightarrow\!32\!\rightarrow\!2$ and $2\!\rightarrow\!32\!\rightarrow\!4$ SiLU networks. The linear interface has 22 parameters (10 transmitter and 12 receiver); the nonlinear interface has 454 (226 and 228). Figure~\ref{fig:ablation_mapper} compares these complete interfaces within each rate: CBR $1/192$ at $f=8$ and $1/48$ at $f=4$.
The linear interface achieves lower LPIPS and DISTS at every displayed SNR under both channels and both rates. Its AWGN mean LPIPS is 0.1510 versus 0.1623 at $f=8$, and 0.0845 versus 0.1013 at $f=4$. Under block Rayleigh, the corresponding pairs are 0.2034/0.2182 and 0.1415/0.1537. These measurements support the compact linear interface across the two communication budgets.

\begin{center}\begin{minipage}{\linewidth}\centering
\includegraphics[width=\linewidth]{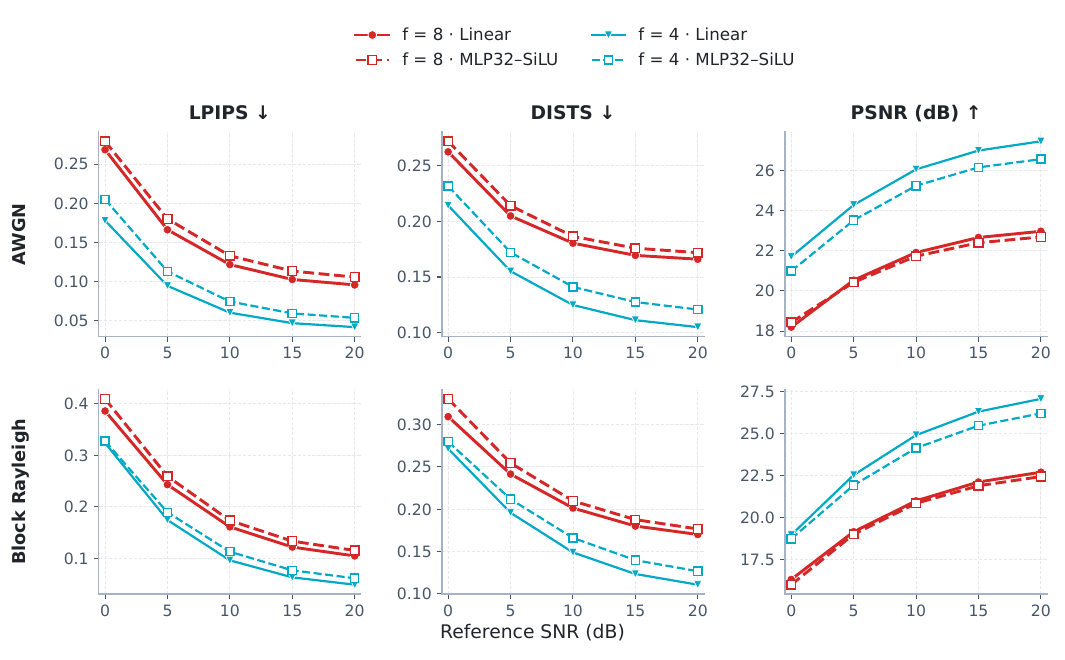}
\captionof{figure}{\textbf{Linear and nonlinear interface architectures at two rates.} Rows show AWGN and block Rayleigh; columns show LPIPS, DISTS, and PSNR on the same Tecnick100 RGB256 crops, with five realizations per image and SNR.}
\label{fig:ablation_mapper}
\end{minipage}\end{center}
\Needspace{450pt}
\paragraph{Constellation PAPR target.}
At $K=M=256$ and $f=4$, we vary the uniform-constellation PAPR target $\kappa\in\{2.0,2.5,3.0,3.5\}$ with affine transmit and receive mappings. Figure~\ref{fig:ablation_papr} reports the complete fixed-checkpoint comparison under the same RGB8 evaluation protocol. The target is in linear scale and constrains constellation geometry; it does not impose per-image power normalization.
The default $\kappa=2.5$ achieves the best PSNR, LPIPS, and DISTS at all displayed 5--20~dB operating points under both channels. It also has the best SNR-averaged values for all three metrics under both channels; mean LPIPS is 0.0789 for AWGN and 0.1357 for block Rayleigh.

\begin{center}\begin{minipage}{\linewidth}\centering
\includegraphics[width=\linewidth]{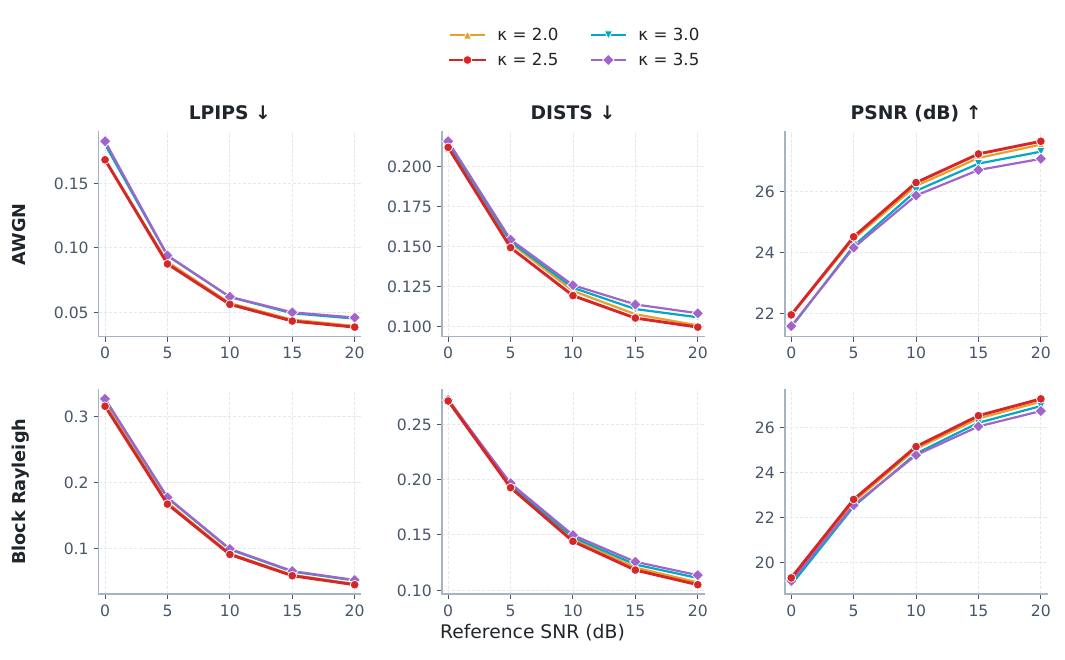}
\captionof{figure}{\textbf{Sensitivity to the configured PAPR target at CBR $1/48$.} Rows show AWGN and block Rayleigh; columns show LPIPS, DISTS, and PSNR on the same Tecnick100 RGB256 crops, with five realizations per image and SNR.}
\label{fig:ablation_papr}
\end{minipage}\end{center}

\Needspace{0.78\textheight}
\subsection{Progressive Cross-SNR Reconstructions with a Single Frozen Checkpoint}
\label{app:qualitative}
Figure~\ref{fig:progressive_frozen_rayleigh} follows lettering and fine stripes across five reference SNRs under block Rayleigh fading. Every reconstruction uses the same frozen main-system $K=256$, $f=8$ checkpoint, training-calibrated scale, and 1,024-use interface. Each image retains its block-fading coefficient across the SNR sweep, with SNR-specific noise draws from the common evaluation schedule. Values below the images are measured on the complete RGB256 crop.

\begin{center}\begin{minipage}{\linewidth}\centering
\includegraphics[width=\linewidth]{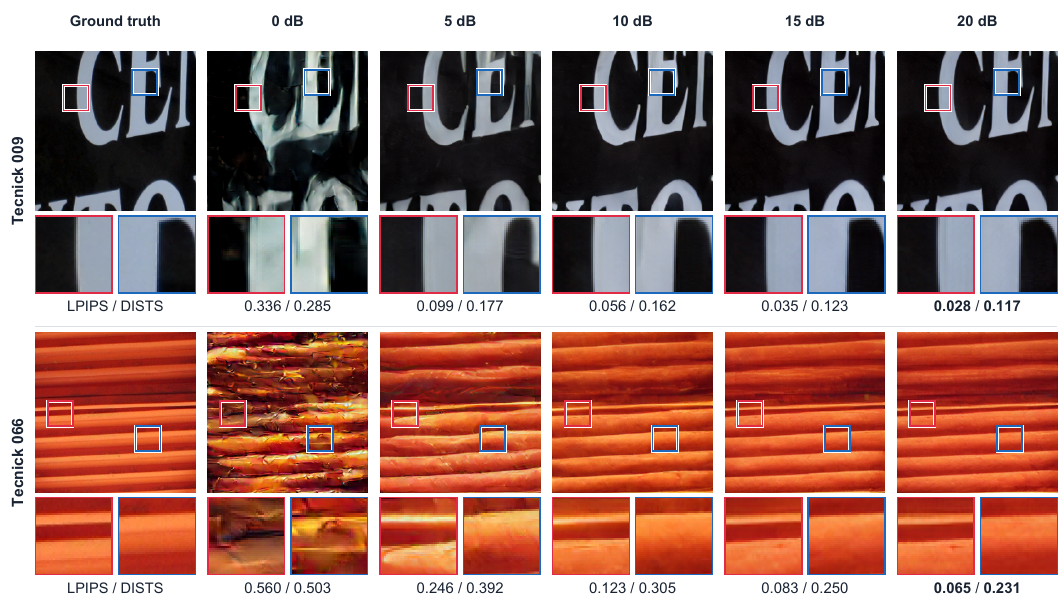}
\captionof{figure}{\textbf{Cross-SNR reconstruction with one frozen model.} Tecnick~009 and~066, 1,024 uses, block Rayleigh fading, and the same source regions at every SNR. LPIPS and DISTS evaluate the complete RGB256 crops.}
\label{fig:progressive_frozen_rayleigh}
\end{minipage}\end{center}

\Needspace{0.85\textheight}
\subsection{Receiver Constraint at a Fixed Checkpoint}
\label{app:receiver_intervention}
We compare continuous reception $G(R(\mathbf{y}))$ with source-codebook projection $G(Q_{\mathcal C}(R(\mathbf{y})))$. Projection selects the nearest four-dimensional codeword before the decoder's latent projection; the decoder's spatial conditioning uses the resulting latent. The paths share the main-system $K=256$, $f=8$ checkpoint, transmitted indices, power scale, and received observations.

All 100 Tecnick images use central RGB256 crops without resizing, 1,024 complex uses (CBR $1/192$), and AWGN at $\{0,5,10,15,20\}$~dB. One common channel realization per image and SNR is used for both receivers. PSNR, LPIPS, and DISTS are evaluated after rounding reconstructions to RGB8. No model is retrained for the intervention.

\begin{figure}[htbp]\centering
\includegraphics[width=\linewidth]{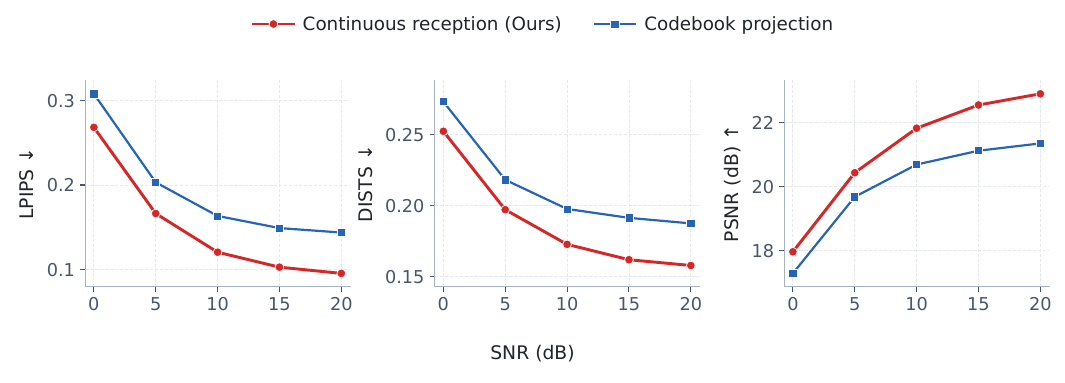}
\caption{\textbf{Source-codebook projection at a fixed main-system checkpoint.} Continuous reception and nearest-codeword projection use identical transmitted symbols and noisy observations on all 100 Tecnick crops. The five-point grid spans 0--20~dB.}
\label{fig:receiver_intervention}
\end{figure}

Continuous reception improves mean PSNR by 0.67--1.55~dB over the five SNRs and lowers LPIPS and DISTS throughout. At 20~dB, continuous/projected reconstruction achieves 22.90/21.35~dB PSNR, 0.0952/0.1437 LPIPS, and 0.1580/0.1875 DISTS. Table~\ref{tab:receiver_noiseless} provides the corresponding noise-free references; Appendix~\ref{app:s3_same_observation} adds physical-constellation snapping and local error maps.

\begin{table}[htbp]\centering\small
\caption{\textbf{Noise-free reception with the main-system model.} Tecnick100 means, $K=256$, $f=8$, 1,024 symbols, and the same frozen weights as Figure~\ref{fig:receiver_intervention}.}
\label{tab:receiver_noiseless}
\begin{tabular}{lrrr}\toprule
Receiver latent & PSNR $\uparrow$ & LPIPS $\downarrow$ & DISTS $\downarrow$\\\midrule
Continuous $R(\mathbf{s})$ & \textbf{23.08} & \textbf{0.0920} & \textbf{0.1558}\\
Projected $Q_{\mathcal C}(R(\mathbf{s}))$ & 21.18 & 0.1473 & 0.1880\\
\bottomrule\end{tabular}\end{table}

\FloatBarrier
\Needspace{0.99\textheight}
\section{Frozen-Source and Single-Scale Adaptation Comparisons}
\label{app:adaptation_controls}

\paragraph{Frozen EF-LIC and RDVQ source structures.}
EF-LIC and RDVQ retain frozen source encoders and codebooks while their communication interfaces and native reconstruction modules undergo 50k adaptation steps. The adaptation split contains 299,976 OpenImage training images and 24 source-disjoint validation images. Within each backbone, the hard and continuous routes match reconstruction objectives, selection rules, images, channel-use counts, and Gaussian noise realizations. MSE and MSE+DISTS are separate adaptation objectives.

Evaluation uses native-resolution Kodak (24 images) and central $512\times512$ crops from DIV2K validation (100), Tecnick (100), and a high-resolution test split (428 images). DIV2K and Tecnick crops use original images without resizing; the high-resolution split contains preprocessed $768\times768$ images. EF-LIC/RDVQ transmit 1,632/2,016 complex symbols per Kodak image and 1,088/1,344 per crop. All eight H/C checkpoints (two backbones and two objectives) remain fixed across the latter three domains. Metrics are computed from the recorded reconstructed images. Paired-image confidence intervals use 10,000 bootstrap resamples.

\paragraph{Cross-domain reconstruction.}
For EF-LIC and RDVQ, the complete interface (C) raises mean PSNR over regular-QAM hard lookup (H) by 2.61--5.64 and 3.62--6.23~dB, respectively, after 50k-step adaptation with frozen source encoders and codebooks. These ranges cover DIV2K, Tecnick, and the high-resolution test split across 0--25~dB AWGN and both adaptation objectives (MSE and MSE+DISTS). For these C--H comparisons, LPIPS and DISTS are also lower at every evaluated noisy SNR. Figure~\ref{fig:crossdomain_fullset_psnr} reports the PSNR differences.

\paragraph{Physical posterior-mean reception.}
A soft-decoding control uses regular 4,096-QAM and the physical noise variance to estimate a posterior-mean source embedding. Its decoder and latent projection are independently trained for this input, with the source encoder and codebook fixed. On native-resolution Kodak at 10~dB AWGN, it obtains 13.853~dB PSNR, 0.9679 LPIPS, and 0.7478 DISTS; learned geometry with continuous reception obtains 17.218~dB, 0.8712, and 0.4296, respectively. This comparison distinguishes a source-adapted continuous interface from posterior averaging on a regular constellation.
\label{app:posterior_receiver_control}

\begin{center}
 \includegraphics[width=.90\linewidth]{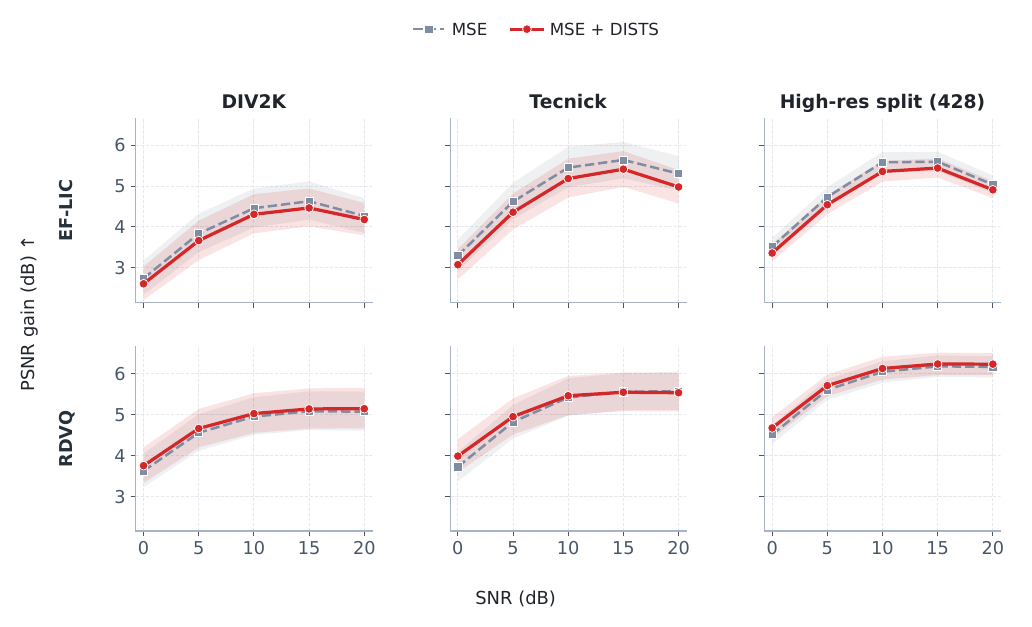}
 \captionof{figure}{\textbf{Complete-interface adaptation on frozen EF-LIC and RDVQ sources.}
 PSNR differences between the complete learned-geometry/continuous-reconstruction interface and the regular-QAM/hard-lookup control. Rows identify EF-LIC and RDVQ; columns identify DIV2K, Tecnick, and the high-resolution test split (428 images). The two curves use MSE and MSE+DISTS adaptation. Bands show paired-image 95\% bootstrap confidence intervals.}
 \label{fig:crossdomain_fullset_psnr}
\end{center}

\subsection{Complete Single-Scale VQ Routes on Central RGB256 Crops}
\label{app:matched_vq_rgb256}

\begin{center}\begin{minipage}{\linewidth}\centering
\includegraphics[width=\linewidth]{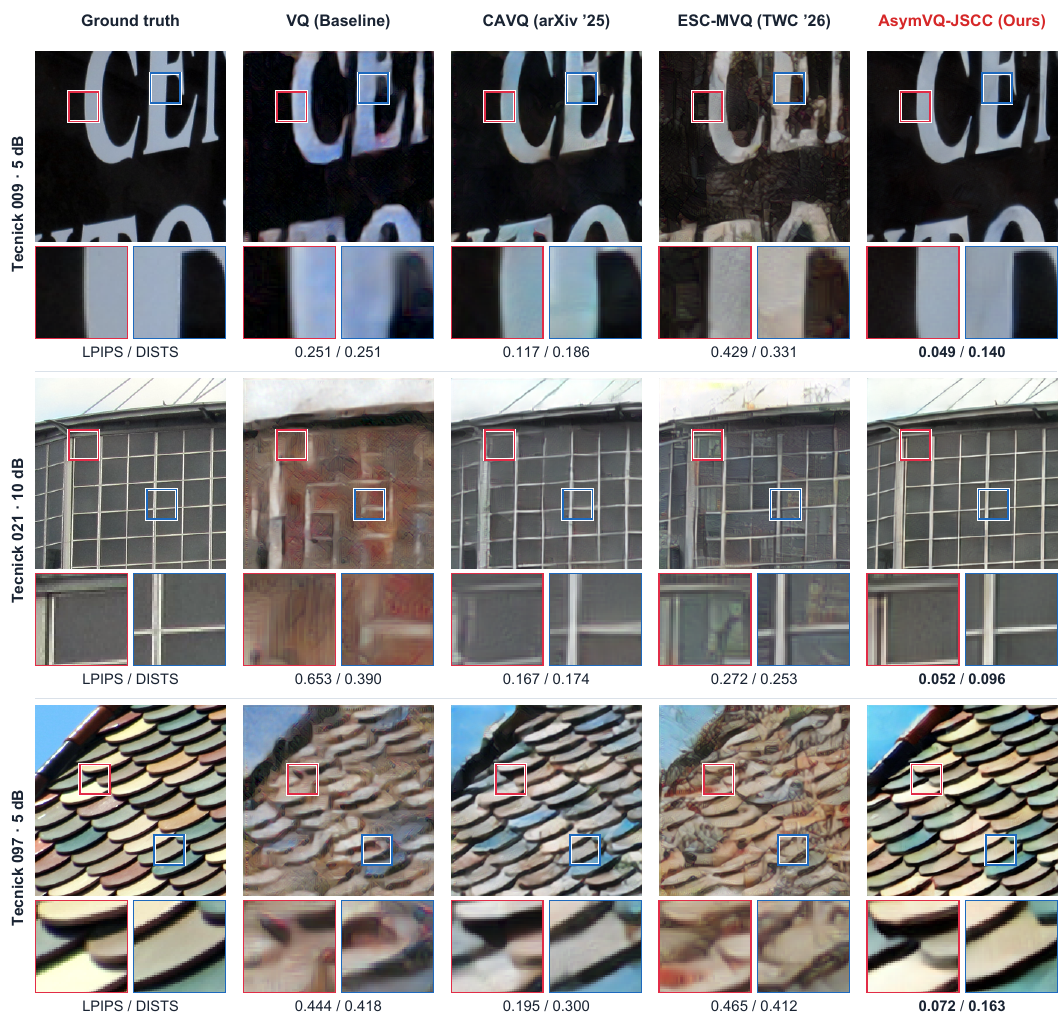}
\captionof{figure}{\textbf{Matched VQ routes on high-frequency structures.} Tecnick~009 (lettering, 5~dB), 021 (window grid, 10~dB), and 097 (roof tiles, 5~dB). VQ, CAVQ, ESC-MVQ, and AsymVQ-JSCC share the pretrained $f=4$, $K=256$ source backbone and clean/noisy MSE+$0.1$DISTS adaptation objective at CBR $1/48$. Regions are selected from ground truth and enlarged $3\times$; LPIPS and DISTS cover the complete RGB256 crop.}
\label{fig:qualitative_tecnick100}
\end{minipage}\end{center}

Figure~\ref{fig:matched_vq_snr} compares four complete routes: VQ, CAVQ, ESC-MVQ, and AsymVQ-JSCC. They start from the same pretrained source core, with $f=4$, $K=256$, and four-dimensional embeddings. To compare communication interfaces under a common reconstruction target, all four routes use a shared clean/noisy MSE+$0.1$DISTS objective and 50k optimizer updates. LPIPS measures perceptual quality beyond the losses optimized during this adaptation. The shared backbone supplies the encoder, latent projections, and image decoder; each route implements its own quantization, gradient, and channel interface.

\paragraph{VQ and CAVQ training.}
Both use row-major regular 256-QAM, actual AWGN transmission, and hard maximum-likelihood detection. VQ decodes the received codeword in the forward pass and uses a source-assignment straight-through gradient, without channel-transition weighting. Its ordinary quantization penalty uses the transmitted codeword: $\operatorname{MSE}(\mathbf z,\operatorname{sg}(\mathbf e_{\mathrm{tx}}))+0.25\operatorname{MSE}(\operatorname{sg}(\mathbf z),\mathbf e_{\mathrm{tx}})$. Thus transition weighting is absent from both the gradient surrogate and codebook objective. CAVQ uses transition-aware gradients and expected codebook distortion. The shared-backbone quantizer uses explicit assignments and gradient-based codebook updates in place of CVQ EMA/re-anchoring. VQ starts with a fresh optimizer and trains at integer SNRs sampled uniformly from 0--25~dB. Every 1,000 updates, held-out validation at $\{0,5,10,15,20,25\}$~dB selects by mean received PSNR. VQ selects 20k updates; CAVQ and AsymVQ-JSCC retain their 48k and 45k selections.

\paragraph{ESC-MVQ training and public plans.}
The ESC-MVQ implementation~\citep{shin2025esc} activates five codebook candidates in successive 10k-update stages, retaining earlier candidates and the shared optimizer state. Gradients accumulate over the active candidates before each optimizer update: 50k updates entail 150k active-candidate branch passes. Training combines each candidate's clean/noisy image objective with ESC's channel-distortion and crossover-probability regularization, using its bit-flip channel. Candidate weights are proportional to $0.8^{u+1}$ over the active prefix. The stage-five checkpoints at 41k--50k updates are eligible for held-out validation selection by six-SNR mean PSNR, with earlier updates breaking ties; 50k is selected.

Deployment uses JCAP restricted to Gray 256-QAM: 4,096 symbols carry 32,768 bits without padding. Training-set averages supply the distortion statistics used with public reference SNR to determine codebook assignments and power plans. Transmitter and receiver independently reconstruct the frozen plan; it carries no image-dependent selector bits. The 0 and 5~dB plans scale infeasible nominal target powers to the fixed budget before calibration. A training-set amplitude scalar is then frozen for each public SNR plan, with no test-image normalization. This fixes the modulation and planning scope of the single-scale adaptation separately from the native EF-LIC comparison in Appendix~\ref{app:native_ef_esc}.

\paragraph{Matched evaluation.}
All four routes evaluate the 100 Tecnick central $256\times256$ RGB crops without resizing, using 4,096 complex symbols (CBR $1/48$). AWGN has complex variance $N_0=10^{-\gamma/10}$ at reference SNR $\gamma\in\{0,5,10,15,20\}$~dB. Each route uses one channel realization per image and SNR with a shared seed schedule. Training-set calibration is frozen before evaluation. The routes are compared on common images and reference channel conditions, with their own transmitted symbols and reconstruction rules.

Metrics evaluate the saved RGB8 reconstructions against the same source crops. AsymVQ-JSCC improves PSNR, LPIPS, and DISTS across the measured SNR range. Over 0--20~dB AWGN, the PSNR gain over CAVQ is 2.79--4.04~dB, matching the main-paper comparison.

Figure~\ref{fig:qualitative_tecnick100} compares printed lettering, a window grid, and repeated roof tiles at 5 and 10~dB; metrics cover each complete central crop.

\paragraph{Cross-SNR comparisons.}
Table~\ref{tab:matched_vq_snr_margin} compares AsymVQ-JSCC at reference SNR $s$ with CAVQ at $s+5$, over the measured grid. PSNR, LPIPS, and DISTS favor AsymVQ-JSCC. These comparisons use the fixed-calibration reference SNR defined in Appendix~\ref{app:physical_protocol}.

\begin{table}[htbp]
 \centering\small
 \caption{\textbf{Reconstruction at lower reference SNR.} Each row compares existing measured points: AsymVQ-JSCC at $s$ and CAVQ at $s+5$. Positive entries indicate PSNR gain or perceptual-distance reduction for AsymVQ-JSCC.}
 \label{tab:matched_vq_snr_margin}
 \begin{tabular}{ccrrr}
 \toprule
 Ours SNR (dB) & CAVQ SNR (dB) & PSNR gain (dB) & LPIPS reduction & DISTS reduction\\
 \midrule
 0 & 5 & \textbf{0.9864} & \textbf{0.070876} & \textbf{0.030904}\\
 5 & 10 & \textbf{2.1922} & \textbf{0.112463} & \textbf{0.061598}\\
 10 & 15 & \textbf{2.6595} & \textbf{0.102750} & \textbf{0.066392}\\
 15 & 20 & \textbf{2.3612} & \textbf{0.070610} & \textbf{0.052525}\\
 \bottomrule
 \end{tabular}
\end{table}

\FloatBarrier

\subsection{Inference Latency and Perceptual Rate Efficiency}
\label{app:system_runtime}

\begin{center}\begin{minipage}{\linewidth}\centering
\includegraphics[width=.98\linewidth]{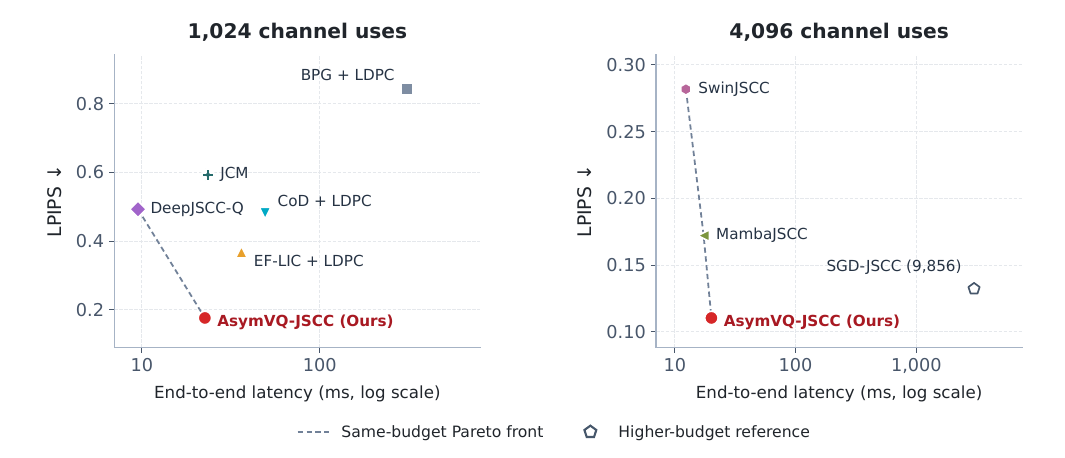}
\captionof{figure}{\textbf{Rayleigh perceptual quality and implementation timing at matched budgets.} Quality is the equal-weight mean of Kodak, Tecnick, DIV2K, and CLIC at 10~dB block Rayleigh; latency is the separately measured AWGN implementation reference from Table~\ref{tab:runtime_current256}. Dashed frontiers connect only equal-budget points. Hollow markers indicate higher-budget references; DiffJSCC has no Rayleigh quality measurement.}
\label{fig:runtime_pareto}
\end{minipage}\end{center}

Table~\ref{tab:bd_rate_expanded} separates rate savings from the measured operating-point latency and quality in Table~\ref{tab:runtime_current256}. The single-scale mapper and receiver contain 22 learnable scalar parameters: ten in the $4\!\to\!2$ transmitter and twelve in the $2\!\to\!4$ receiver. The matched RDVQ interface timings are reported separately in Table~\ref{tab:runtime_compact_v6}.

\begin{center}\begin{minipage}{\linewidth}
\centering\small
\captionof{table}{\textbf{Perceptual BD-rate under block Rayleigh at 10~dB.} EF-LIC+LDPC is the zero anchor. Negative values denote channel-use savings over each pair's shared quality interval. Panels include method families with computable entries on all four datasets. Bold highlights the largest saving and underline marks the second-largest saving in each panel and dataset.}
\label{tab:bd_rate_expanded}
\begin{tabular*}{\linewidth}{@{\extracolsep{\fill}}lrrrr@{}}
\toprule
Method & Kodak & Tecnick & DIV2K & CLIC \\
\midrule
\multicolumn{5}{l}{\textit{Block Rayleigh; LPIPS BD-rate (\%)}} \\
BPG + LDPC & 747.97 & 1050.58 & 1042.52 & 1070.71 \\
CoD + LDPC & 118.79 & 123.52 & 107.65 & 151.66 \\
EF-LIC + LDPC & 0.00 & 0.00 & 0.00 & 0.00 \\
EF-LIC + AsymVQ-JSCC (Ours) & \underline{-40.21} & \underline{-49.90} & \underline{-44.66} & \underline{-33.36} \\
AsymVQ-JSCC (Ours) & \textbf{-87.43} & \textbf{-87.83} & \textbf{-88.28} & \textbf{-88.69} \\
\midrule
\multicolumn{5}{l}{\textit{Block Rayleigh; DISTS BD-rate (\%)}} \\
BPG + LDPC & 933.37 & 1140.51 & 1139.29 & 1169.99 \\
CoD + LDPC & 46.62 & 27.58 & 28.62 & 36.77 \\
EF-LIC + LDPC & 0.00 & 0.00 & 0.00 & 0.00 \\
EF-LIC + AsymVQ-JSCC (Ours) & \underline{-73.27} & \underline{-77.38} & \underline{-78.62} & \underline{-70.25} \\
AsymVQ-JSCC (Ours) & \textbf{-80.28} & \textbf{-80.61} & \textbf{-83.11} & \textbf{-81.36} \\
\bottomrule
\end{tabular*}
\end{minipage}\end{center}

\begin{center}\begin{minipage}{\linewidth}\centering\small
\captionof{table}{\textbf{Method comparison under block Rayleigh at 10~dB.} Results are grouped by channel budget. LPIPS and DISTS are equal-weight means of the four RGB256 dataset means at 10~dB block Rayleigh. Latency is the median end-to-end time on an RTX4090 at batch size one, following the timing protocol below. LPIPS matches Figure~\ref{fig:runtime_pareto}. Within the medium- and high-budget groups, bold and underline denote the best and second-best perceptual quality, respectively. The medium-budget group includes the 544-use operating point; each row reports its channel budget.}
\label{tab:runtime_current256}
\begin{tabular*}{\linewidth}{@{\extracolsep{\fill}}lrrrr@{}}\toprule
Method & Budget $B$ & Total (ms) $\downarrow$ & LPIPS $\downarrow$ & DISTS $\downarrow$\\\midrule
\multicolumn{5}{l}{\textit{Ultra-low budgets: 256--272 uses}}\\
AsymVQ-JSCC (Ours) & 256 & 24.31 & 0.2992 & 0.2522\\
EF-LIC + AsymVQ-JSCC (Ours) & 272 & 15.81 & 0.4942 & 0.2918\\
\midrule
\multicolumn{5}{l}{\textit{Medium budgets: 544--1,024 uses}}\\
EF-LIC + AsymVQ-JSCC (Ours) & 544 & 20.05 & 0.3744 & \underline{0.2298}\\
AsymVQ-JSCC (Ours) & 1,024 & 22.62 & \textbf{0.1767} & \textbf{0.1938}\\
BPG + LDPC & 1,024 & 309.83 & 0.8409 & 0.6362\\
CoD + LDPC & 1,024 & 49.35 & 0.4811 & 0.3228\\
EF-LIC + LDPC & 1,024 & 36.30 & \underline{0.3684} & 0.2917\\
DeepJSCC-Q & 1,024 & 9.52 & 0.4924 & 0.3220\\
JCM & 1,024 & 23.49 & 0.5929 & 0.3618\\
\midrule
\multicolumn{5}{l}{\textit{High budget: 4,096 uses}}\\
AsymVQ-JSCC (Ours) & 4,096 & 20.11 & \textbf{0.1104} & \underline{0.1479}\\
SwinJSCC & 4,096 & 12.37 & 0.2815 & 0.2333\\
MambaJSCC & 4,096 & 17.34 & \underline{0.1720} & \textbf{0.1408}\\
\midrule
\multicolumn{5}{l}{\textit{Higher-budget diffusion reference}}\\
SGD-JSCC & 9,856 & 3003.07 & 0.1322 & 0.1436\\
\bottomrule\end{tabular*}\end{minipage}\end{center}

\paragraph{Timing protocol.}
Reference latency measurements use 10~dB AWGN on an exclusive RTX4090, dual Intel Xeon Gold 5315Y CPUs, four CPU computation threads, and batch size one. Inputs are central RGB256 crops from Kodak01/07/13. Fast configurations use five warmups per stage and ten repetitions per image (30 timed samples); BPG and diffusion configurations use one warmup and one repetition per image (three samples). Every sample is CUDA-synchronized. Fast neural paths use FP32 with TF32 disabled; CoD retains BF16, the DiffJSCC caption module retains FP16, and digital EF-LIC and DiffJSCC retain their original cuDNN modes. Digital timings include source processing, 20-iteration CPU LDPC decoding, and data transfers. BPG includes CLI and temporary-file overhead at frozen QPs; other paths exclude file I/O. DiffJSCC retains its internal $512\times512$ processing and SGD-JSCC its four-patch processing. Metric computation and over-the-air propagation are excluded. DiffJSCC takes approximately 6.1~s at its native 2,048- and 8,192-use settings; its available quality evaluations use AWGN.

\paragraph{Communication-interface cost.}
Table~\ref{tab:interface_timing} isolates the 22-parameter interface in the evaluated single-scale models. It takes 0.061--0.112~ms across the three rates, accounting for 0.29--0.48\% of the measured forward-pass time. Each measurement records adjacent CUDA-event intervals within one serial forward pass, making the reported mean backbone and interface times additive. The backbone includes encoder, source assignment, and decoder; the interface includes constellation mapping, fixed power scaling, AWGN addition, and affine reception. All three rates are timed on one RTX4090 using FP32, batch size one, and TF32 disabled, with three Kodak crops, five warmups, and 30 measured passes per crop. Inputs and outputs remain on the GPU. These device-timeline means complement the end-to-end wall-time medians in Table~\ref{tab:runtime_current256}.

\begin{center}\begin{minipage}{\linewidth}\centering\small
\captionof{table}{\textbf{Additive mean latency of the single-scale interface.} Means over 90 serial passes per rate at 10~dB AWGN. Rounded backbone and interface entries sum to the displayed total; the final column gives the interface fraction before rounding.}
\label{tab:interface_timing}
\begin{tabular*}{\linewidth}{@{\extracolsep{\fill}}rrrrrrr@{}}
\toprule
$f$ & Budget $B$ & Backbone (ms) & Interface (ms) & Interface parameters & Total (ms) & Interface (\%)\\\midrule
16 & 256 & 23.134 & \textbf{0.112} & 22 & 23.246 & \textbf{0.48}\\
8 & 1,024 & 21.094 & \textbf{0.061} & 22 & 21.155 & \textbf{0.29}\\
4 & 4,096 & 19.473 & \textbf{0.065} & 22 & 19.538 & \textbf{0.33}\\
\bottomrule\end{tabular*}\end{minipage}\end{center}

\paragraph{BD-rate computation.}
With $q=-D$ for either perceptual distance $D$, we interpolate $\ln B$ against $q$ using PCHIP and integrate over each pair's shared quality interval $[q_0,q_1]$:
\begin{equation}
 \mathrm{BD\mbox{-}rate}=100\!\left[\exp\!\left(\frac{1}{q_1-q_0}\int_{q_0}^{q_1}\bigl[\ln B_{\mathrm{method}}(q)-\ln B_{\mathrm{EF-LIC+LDPC}}(q)\bigr]\,dq\right)-1\right]\%.
 \label{eq:bd_rate_alex}
\end{equation}
The perceptual distance remains on its linear scale, and all integration endpoints lie within the measured curves. With two points, interpolation reduces to a straight line in $(q,\ln B)$. Replacing $B$ with CBR gives identical percentages. Results follow the standard Bj\o ntegaard PCHIP integration protocol.

\paragraph{Rate savings under Rayleigh fading.}
At 10~dB block Rayleigh fading, the single-scale AsymVQ-JSCC family saves 87.43--88.69\% of channel uses relative to EF-LIC+LDPC across the four datasets; EF-LIC+AsymVQ-JSCC saves 33.36--49.90\%. Computed over each method's shared LPIPS quality interval with the anchor, these savings demonstrate the rate efficiency of continuous reconstruction under fading. The EF-LIC plug-in uses native $256\times256$ inputs, while digital EF-LIC selects source resolution on development data at each budget. Latencies are separate AWGN measurements: EF-LIC+AsymVQ-JSCC takes 15.81~ms at 272 uses; the lowest total is DeepJSCC-Q's 9.52~ms at 1,024 uses.

\paragraph{Direct-token runtime.}
On an RTX4090 with FP32, batch size one, and $512\times512$ inputs, median latencies are 18.81~ms for EF-LIC, 49.57~ms for RDVQ, and 109.30--119.92~ms for the single-scale family. The warmed-up, CUDA-synchronized RGB-to-RGB measurements exclude image/metric I/O, entropy coding, and LDPC. They describe the direct-token configurations at their respective channel budgets.

\paragraph{Matched receiver timing protocol.}
\label{app:matched_receiver_timing}

\begin{table}[t]
 \centering
 \caption{\textbf{Measured runtime of RDVQ adaptation routes.}
 Median milliseconds on an RTX4090 (FP32, batch one), with matched MSE adaptation and 1,344 complex uses per $512\times512$ crop. Appendix~\ref{app:matched_receiver_timing} details the timing protocol.}
 \label{tab:runtime_compact_v6}
 \setlength{\tabcolsep}{4pt}
 \small
 \begin{tabular}{lrr}
  \toprule
  Route & Interface (ms) & RGB-to-RGB (ms)\\
  \midrule
  H: regular QAM, hard & 0.397 & 49.706\\
  LH: learned QAM, hard & 0.404 & 49.701\\
  \textbf{C: learned QAM, affine (Ours)} & \textbf{0.209} & \textbf{49.695}\\
  \bottomrule
 \end{tabular}
\end{table}

For MSE-adapted RDVQ, continuous reception takes 0.209~ms versus 0.397--0.404~ms for hard lookup; RGB-to-RGB latency remains approximately 49.7~ms for all three routes (Table~\ref{tab:runtime_compact_v6}).

Table~\ref{tab:runtime_compact_v6} compares the regular-QAM/hard (H), learned-QAM/hard (LH), and learned-QAM/affine (C) RDVQ routes with the same MSE adaptation objective and 1,344 complex uses per $512\times512$ image. Measurements use an RTX4090, FP32, batch size one, eight fixed Tecnick crops, 20 warmups, and three CUDA-synchronized repetitions per image. The table gives medians over 24 measurements per configuration and stage. Geometry and lookups are precomputed; image I/O, metric computation, entropy coding, and LDPC are excluded. Interface timing covers lookup of precomputed transmit coordinates, AWGN simulation, and either hard detection with source lookup or affine reception.

\FloatBarrier
\section{Joint Native EF-LIC Adaptation with an ESC-MVQ Comparator}
\label{app:native_ef_esc}

\begin{figure*}[t]
    \centering
    \includegraphics[width=\textwidth]{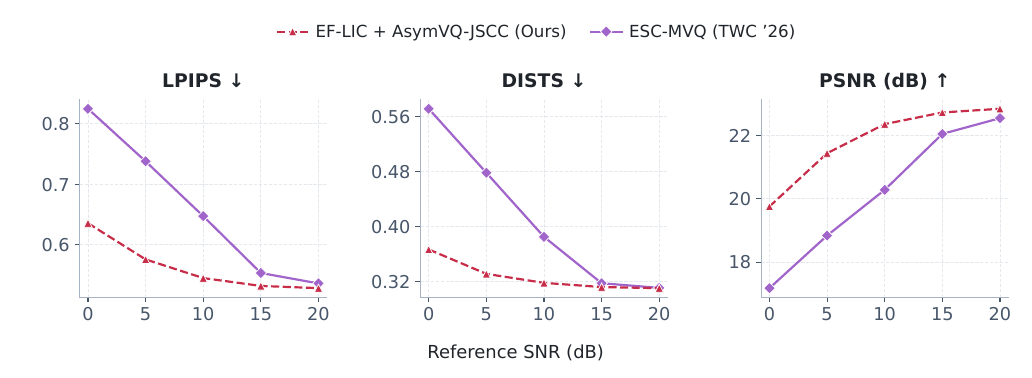}
    \caption{\textbf{Higher PSNR and lower LPIPS across noise levels on native EF-LIC.} At 3,504 complex uses per Kodak image, the continuous route gains 0.298--2.604~dB PSNR and reduces LPIPS by 0.0078--0.1894 over ESC-MVQ-adapted (native EF) across 0--20~dB. DISTS is lower throughout.}
    \label{fig:native_ef_esc}
\end{figure*}

\paragraph{Models and reconstruction protocol.}
We compare our jointly adapted native EF-LIC route (C) and ESC-MVQ-adapted (native EF-LIC) on the same native EF-LIC architecture. Each uses a frozen checkpoint after 25,000 joint-training steps. The ESC comparator adapts the JCAMP objective consistently with Eq.~(38) of ESC-MVQ~\citep{shin2025esc}, with public plans fitted on training data and frozen for each image orientation and SNR. We evaluate all 24 whole Kodak RGB images at their original $512\times768$ or $768\times512$ resolution, using 3,504 complex channel uses per image. The displayed AWGN sweep uses $\{0,5,10,15,20\}$~dB. Reconstructed pixels are clamped and rounded to 8-bit RGB; PSNR, LPIPS, and DISTS compare these predictions with the original RGB targets. Each plotted value is the arithmetic mean over the 24 images.

\paragraph{Native adaptation.}
C jointly optimizes the source encoder, codebooks, decoder, and five stream-specific mapper--receiver pairs; each receiver combines an affine map and a residual MLP with zero-initialized output. Sending every token twice and 240 public positions a third time gives 3,504 symbols, combined by maximal-ratio reception. ESC uses five noise-specific codebooks per stream with frozen training-derived JCAMP plans. Both routes share source-image/crop sequences and L1, perceptual, and PatchGAN objectives. ESC's 25,000 updates entail 75,000 active-branch passes: stage $v$ weights branches $u=1,\ldots,v$ proportionally to $0.8^u$, then normalizes. This adaptation omits the additional latent hinge penalty.

\paragraph{Channel and power.}
Both routes use reference variance $N_0=10^{-\gamma/10}$ ($N_0/2$ per real component), independent realizations from the same noise distribution and numerical seed schedule, and maximal-ratio combining for repeats. C retains training-set amplitude calibration and ESC its frozen public plans; neither normalizes test images.

\FloatBarrier
\section{Receiver Controls and Fixed-Observation Analysis}
\label{app:receiver_controls}

\subsection{Fixed-observation reception intervention}
\label{app:s3_same_observation}
The single-scale $f=4$ diagnostic fixes the DISTS-adapted checkpoint, training-set scale, and received IQ observations for all 100 central-RGB256 Tecnick images at 10~dB AWGN and 4,096 uses (CBR $1/48$). One fixed channel realization is used per image. For transmitted index $i_t$ and receiver input $y_t$, continuous reconstruction uses $G(R(\mathbf{y}))$. The hard intervention replaces every $y_t$ by its nearest constellation point $s_{j_t}$ before the same $R$ and $G$; the noiseless reference follows $G(R(\mathbf{s}_{\mathbf{i}}))$. This isolates the effect of hard snapping within the trained continuous decoder; the independently trained receivers are compared in Appendix~\ref{app:adaptation_controls}.

Across the 100 images, continuous reception improves mean PSNR by 0.524~dB and lowers mean LPIPS/DISTS by 0.00735/0.00937 relative to whole-packet hard snapping; 86 images improve in all three metrics. The lower-budget intervention below tests the same principle at stronger channel noise.

\begin{figure}[htbp]\centering
\includegraphics[width=.78\linewidth]{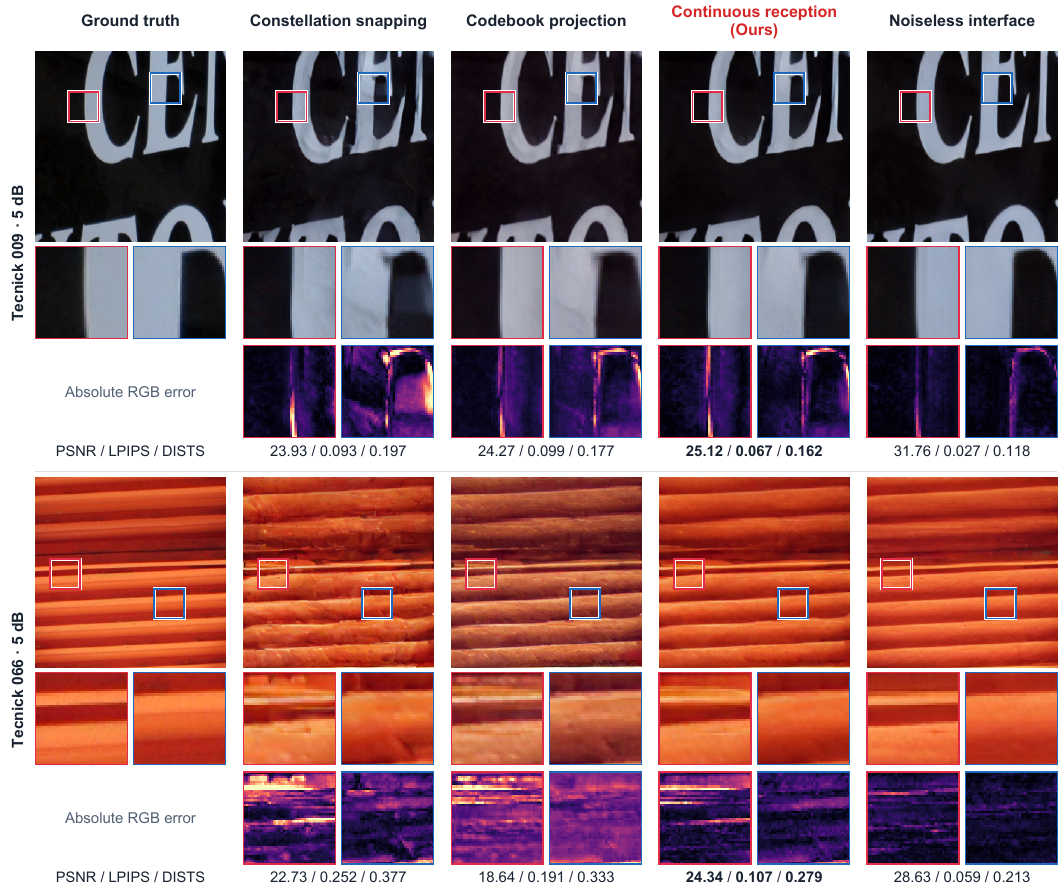}
\includegraphics[width=.42\linewidth]{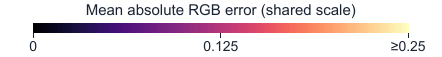}
\caption{\textbf{Fixed observations at 5~dB and CBR $1/192$.} Tecnick~009 and~066 illustrate measured gains on lettering and stripes. Noisy receivers share each observation. Red/blue crops and corresponding RGB-error maps use the same $3\times$ enlargement and color scale.}
\label{fig:s3_noiseless_full}
\end{figure}

\paragraph{Lower-budget fixed-observation comparison.}
The main-system $K=256$, $f=8$ checkpoint is evaluated on all 100 Tecnick central RGB256 crops at 1,024 uses, with its training-set power scale fixed. Continuous reception, constellation snapping, and source-codebook projection share each received observation. The five-SNR means are reported in Appendix~\ref{app:receiver_intervention}. At 5~dB, continuous reception improves all three metrics over both noisy discrete interventions on 74 of the 100 images. Figure~\ref{fig:s3_noiseless_full} illustrates the corresponding differences on lettering and fine stripes. These paired interventions change reception while preserving the source representation and decoder.

\subsection{Paired score-based channel-denoising adaptation}
\label{app:scdm_paired}
SCDM~\citep{mo2025scdm} uses the frozen JCM $f=8$ source at 1,024 uses. After 20,000 score-model updates, raw-IQ and score-conditioned decoders train for 10,000 updates and select step 9,000 on held-out development. They share source weights, training-power calibration, and one observation per image/SNR. Table~\ref{tab:scdm_paired} evaluates 100 Tecnick crops over 0--20~dB AWGN: raw-IQ reception improves all three metrics throughout and takes about 22~ms versus 2.58--5.60~s.

\begin{center}\begin{minipage}{\linewidth}\centering\small
\captionof{table}{\textbf{Paired raw-IQ and SCDM-adapted receivers.} Matched source, observations, and CBR $1/192$; quality means over 100 images. Latency is the median archived CUDA-synchronized receiver wall time, including RGB decoding and excluding metrics.}
\label{tab:scdm_paired}
\setlength{\tabcolsep}{5pt}
\begin{tabular*}{\linewidth}{@{\extracolsep{\fill}}rcccccccc@{}}
\toprule
 & \multicolumn{4}{c}{Raw-IQ decoder control} & \multicolumn{4}{c}{SCDM-adapted}\\
\cmidrule(lr){2-5}\cmidrule(lr){6-9}
SNR & PSNR $\uparrow$ & LPIPS $\downarrow$ & DISTS $\downarrow$ & ms $\downarrow$ & PSNR $\uparrow$ & LPIPS $\downarrow$ & DISTS $\downarrow$ & ms $\downarrow$\\
\midrule
0 & \textbf{19.162} & \textbf{0.5757} & \textbf{0.3627} & \textbf{21.8} & 16.651 & 0.6540 & 0.3916 & 5597.3\\
5 & \textbf{20.996} & \textbf{0.5047} & \textbf{0.3377} & \textbf{21.7} & 19.415 & 0.5562 & 0.3583 & 4868.6\\
10 & \textbf{21.813} & \textbf{0.4777} & \textbf{0.3274} & \textbf{21.9} & 21.107 & 0.5044 & 0.3395 & 4086.6\\
15 & \textbf{22.187} & \textbf{0.4666} & \textbf{0.3237} & \textbf{21.6} & 21.869 & 0.4820 & 0.3312 & 3389.7\\
20 & \textbf{22.318} & \textbf{0.4629} & \textbf{0.3229} & \textbf{22.0} & 22.112 & 0.4748 & 0.3284 & 2582.5\\
\bottomrule
\end{tabular*}
\end{minipage}\end{center}

\par\smallskip\noindent\textbf{Ethics statement.}
Perceptual reconstruction can alter visual evidence or introduce plausible details. Dataset use and redistribution remain subject to the original terms.


\begin{thebibliography}{29}
\providecommand{\natexlab}[1]{#1}
\providecommand{\url}[1]{\texttt{#1}}
\expandafter\ifx\csname urlstyle\endcsname\relax
  \providecommand{\doi}[1]{doi: #1}\else
  \providecommand{\doi}{doi: \begingroup \urlstyle{rm}\Url}\fi

\bibitem[Bellard(2018)]{bellard2018bpg}
Fabrice Bellard.
\newblock {BPG} image format.
\newblock \url{https://www.bellard.org/bpg/}, 2018.
\newblock Version 0.9.8.

\bibitem[Bo et~al.(2024)Bo, Duan, Shao, and Tao]{bo2024joint}
Yufei Bo, Yiheng Duan, Shuo Shao, and Meixia Tao.
\newblock Joint coding-modulation for digital semantic communications via
  variational autoencoder.
\newblock \emph{IEEE Transactions on Communications}, 72\penalty0 (9):\penalty0
  5626--5640, 2024.

\bibitem[Bourtsoulatze et~al.(2019)Bourtsoulatze, Kurka, and
  G{\"u}nd{\"u}z]{bourtsoulatze2019deep}
Eirina Bourtsoulatze, David~Burth Kurka, and Deniz G{\"u}nd{\"u}z.
\newblock Deep joint source-channel coding for wireless image transmission.
\newblock \emph{IEEE Transactions on Cognitive Communications and Networking},
  5\penalty0 (3):\penalty0 567--579, 2019.

\bibitem[Cao et~al.(2026)Cao, Guo, Qin, and Han]{cao2026eflic}
Hao Cao, Wenqi Guo, Zhijin Qin, and Jungong Han.
\newblock Efficient learned image compression without entropy coding.
\newblock In \emph{Proceedings of the 43rd International Conference on Machine
  Learning}, pages 11158--11181. PMLR, 2026.

\bibitem[Dai et~al.(2022)Dai, Wang, Tan, Si, Qin, Niu, and
  Zhang]{dai2022nonlinear}
Jincheng Dai, Sixian Wang, Kailin Tan, Zhongwei Si, Xiaoqi Qin, Kai Niu, and
  Ping Zhang.
\newblock Nonlinear transform source-channel coding for semantic
  communications.
\newblock \emph{IEEE Journal on Selected Areas in Communications}, 40\penalty0
  (8):\penalty0 2300--2316, 2022.

\bibitem[Ding et~al.(2020)Ding, Ma, Wang, and Simoncelli]{ding2020iqa}
Keyan Ding, Kede Ma, Shiqi Wang, and Eero~P. Simoncelli.
\newblock Image quality assessment: Unifying structure and texture similarity.
\newblock \emph{arXiv preprint arXiv:2004.07728}, 2020.

\bibitem[Esser et~al.(2021)Esser, Rombach, and Ommer]{esser2021taming}
Patrick Esser, Robin Rombach, and Bjorn Ommer.
\newblock Taming transformers for high-resolution image synthesis.
\newblock In \emph{Proceedings of the IEEE/CVF conference on computer vision
  and pattern recognition}, pages 12873--12883, 2021.

\bibitem[Guo et~al.(2024)Guo, Chen, Sun, and Ai]{guo2024digital}
Lei Guo, Wei Chen, Yuxuan Sun, and Bo Ai.
\newblock Digital-sc: Digital semantic communication with adaptive network
  split and learned non-linear quantization.
\newblock \emph{IEEE Transactions on Cognitive Communications and Networking},
  11\penalty0 (4):\penalty0 2499--2511, 2024.

\bibitem[Hu et~al.(2023)Hu, Zhang, Qin, Cai, Yu, and Li]{hu2023robust}
Qiyu Hu, Guangyi Zhang, Zhijin Qin, Yunlong Cai, Guanding Yu, and Geoffrey~Ye
  Li.
\newblock Robust semantic communications with masked vq-vae enabled codebook.
\newblock \emph{IEEE Transactions on Wireless Communications}, 22\penalty0
  (12):\penalty0 8707--8722, 2023.

\bibitem[Huang et~al.(2025)Huang, Yuan, Huang, and Huang]{huang2025d2}
Jianhao Huang, Kai Yuan, Chuan Huang, and Kaibin Huang.
\newblock D$^2$-jscc: Digital deep joint source-channel coding for semantic
  communications.
\newblock \emph{IEEE Journal on Selected Areas in Communications}, 43\penalty0
  (4):\penalty0 1246--1261, 2025.

\bibitem[Jia et~al.(2026)Jia, Zheng, Xue, Li, Li, Guo, Zhang, Li, and
  Lu]{jia2026cod}
Zhaoyang Jia, Zihan Zheng, Naifu Xue, Jiahao Li, Bin Li, Zongyu Guo, Xiaoyi
  Zhang, Houqiang Li, and Yan Lu.
\newblock {CoD}: A diffusion foundation model for image compression.
\newblock In \emph{Proceedings of the IEEE/CVF Conference on Computer Vision
  and Pattern Recognition}, 2026.

\bibitem[Jiang et~al.(2026)Jiang, Long, Han, Chen, Zhu, and Gu]{jiang2026rdvq}
Shiyin Jiang, Wei Long, Minghao Han, Zhenghao Chen, Ce Zhu, and Shuhang Gu.
\newblock Differentiable vector quantization for rate-distortion optimization
  of generative image compression.
\newblock In \emph{Proceedings of the IEEE/CVF Conference on Computer Vision
  and Pattern Recognition}, pages 14440--14450, 2026.

\bibitem[Kurka and G{\"u}nd{\"u}z(2020)]{kurka2020deepjscc}
David~Burth Kurka and Deniz G{\"u}nd{\"u}z.
\newblock Deepjscc-f: Deep joint source-channel coding of images with feedback.
\newblock \emph{IEEE journal on selected areas in information theory},
  1\penalty0 (1):\penalty0 178--193, 2020.

\bibitem[Kurka and G{\"u}nd{\"u}z(2021)]{kurka2021bandwidth}
David~Burth Kurka and Deniz G{\"u}nd{\"u}z.
\newblock Bandwidth-agile image transmission with deep joint source-channel
  coding.
\newblock \emph{IEEE Transactions on Wireless Communications}, 20\penalty0
  (12):\penalty0 8081--8095, 2021.

\bibitem[Lee et~al.(2022)Lee, Kim, Kim, Cho, and Han]{lee2022autoregressive}
Doyup Lee, Chiheon Kim, Saehoon Kim, Minsu Cho, and Wook-Shin Han.
\newblock Autoregressive image generation using residual quantization.
\newblock In \emph{2022 IEEE/CVF conference on computer vision and pattern
  recognition (CVPR)}, pages 11513--11522. IEEE, 2022.

\bibitem[Meng et~al.(2025)Meng, Li, Tang, Yan, and Ge]{meng2025channel}
Zian Meng, Qiang Li, Wenqian Tang, Mingdie Yan, and Xiaohu Ge.
\newblock Channel-aware vector quantization for robust semantic communication
  on discrete channels.
\newblock \emph{arXiv preprint arXiv:2510.18604}, 2025.

\bibitem[Mo et~al.(2025)Mo, Sun, Yao, Chen, Chen, Xu, Ma, Tao, and
  Cui]{mo2025scdm}
Hao Mo, Yaping Sun, Shumin Yao, Hao Chen, Zhiyong Chen, Xiaodong Xu, Nan Ma,
  Meixia Tao, and Shuguang Cui.
\newblock {SCDM}: Score-based channel denoising model for digital semantic
  communications.
\newblock In \emph{IEEE International Conference on Communications (ICC)},
  2025.

\bibitem[Razavi et~al.(2019)Razavi, Van~den Oord, and
  Vinyals]{razavi2019generating}
Ali Razavi, Aaron Van~den Oord, and Oriol Vinyals.
\newblock Generating diverse high-fidelity images with vq-vae-2.
\newblock \emph{Advances in neural information processing systems}, 32, 2019.

\bibitem[Shin et~al.(2026)Shin, Oh, Park, Park, and Jeon]{shin2025esc}
Junyong Shin, Yongjeong Oh, Jinsung Park, Joohyuk Park, and Yo-Seb Jeon.
\newblock Esc-mvq: End-to-end semantic communication with multi-codebook vector
  quantization.
\newblock \emph{IEEE Transactions on Wireless Communications}, 25:\penalty0
  3785--3800, 2026.

\bibitem[Skoglund and Hedelin(1999)]{skoglund1999hadamard}
Mikael Skoglund and Per Hedelin.
\newblock Hadamard-based soft decoding for vector quantization over noisy
  channels.
\newblock \emph{IEEE Transactions on Information Theory}, 45\penalty0
  (2):\penalty0 515--532, 1999.

\bibitem[Tung et~al.(2022)Tung, Kurka, Jankowski, and
  G{\"u}nd{\"u}z]{tung2022deepjscc}
Tze-Yang Tung, David~Burth Kurka, Mikolaj Jankowski, and Deniz G{\"u}nd{\"u}z.
\newblock Deepjscc-q: Constellation constrained deep joint source-channel
  coding.
\newblock \emph{IEEE Journal on Selected Areas in Information Theory},
  3\penalty0 (4):\penalty0 720--731, 2022.

\bibitem[Van Den~Oord et~al.(2017)Van Den~Oord, Vinyals, et~al.]{van2017neural}
Aaron Van Den~Oord, Oriol Vinyals, et~al.
\newblock Neural discrete representation learning.
\newblock \emph{Advances in neural information processing systems}, 30, 2017.

\bibitem[Wang et~al.(2022)Wang, Li, Ma, and Fan]{wang2022constellation}
Mengyang Wang, Jiahui Li, Mengyao Ma, and Xiaopeng Fan.
\newblock Constellation design for deep joint source-channel coding.
\newblock \emph{IEEE Signal Processing Letters}, 29:\penalty0 1442--1446, 2022.

\bibitem[Wu et~al.(2026)Wu, Chen, Tao, Sun, Xu, Zhang, and
  Zhang]{wu2025mambajscc}
Tong Wu, Zhiyong Chen, Meixia Tao, Yaping Sun, Xiaodong Xu, Wenjun Zhang, and
  Ping Zhang.
\newblock {MambaJSCC}: Adaptive deep joint source--channel coding with
  generalized state space model.
\newblock \emph{IEEE Transactions on Wireless Communications}, 25:\penalty0
  9264--9279, 2026.

\bibitem[Yang et~al.(2025{\natexlab{a}})Yang, Wang, Dai, Qin, Niu, and
  Zhang]{yang2024swinjscc}
Ke Yang, Sixian Wang, Jincheng Dai, Xiaoqi Qin, Kai Niu, and Ping Zhang.
\newblock {SwinJSCC}: Taming {Swin Transformer} for deep joint source-channel
  coding.
\newblock \emph{IEEE Transactions on Cognitive Communications and Networking},
  11\penalty0 (1):\penalty0 90--104, 2025{\natexlab{a}}.

\bibitem[Yang et~al.(2025{\natexlab{b}})Yang, Liu, Wang, and
  Kim]{yang2025diffusion}
Mingyu Yang, Bowen Liu, Boyang Wang, and Hun-Seok Kim.
\newblock Diffusion-aided joint source channel coding for high realism wireless
  image transmission.
\newblock \emph{IEEE Transactions on Machine Learning in Communications and
  Networking}, 3:\penalty0 1227--1243, 2025{\natexlab{b}}.

\bibitem[Yi et~al.(2025)Yi, Tianyi, Mingming, and Xinkun]{yi2025hypervq}
Niu Yi, Xu Tianyi, Ma Mingming, and Wang Xinkun.
\newblock Hypervq: Enabling hyperprior entropy modeling for vq-based generative
  image compression.
\newblock \emph{arXiv preprint arXiv:2512.07192}, 2025.

\bibitem[Zhang et~al.(2026)Zhang, Wu, Zhu, Jin, Chen, and
  G{\"u}nd{\"u}z]{zhang2025semantics}
Maojun Zhang, Haotian Wu, Guangxu Zhu, Richeng Jin, Xiaoming Chen, and Deniz
  G{\"u}nd{\"u}z.
\newblock Semantics-guided diffusion for deep joint source-channel coding in
  wireless image transmission.
\newblock \emph{IEEE Transactions on Wireless Communications}, 25:\penalty0
  1547--1564, 2026.

\bibitem[Zhang et~al.(2018)Zhang, Isola, Efros, Shechtman, and
  Wang]{zhang2018unreasonable}
Richard Zhang, Phillip Isola, Alexei~A. Efros, Eli Shechtman, and Oliver Wang.
\newblock The unreasonable effectiveness of deep features as a perceptual
  metric.
\newblock In \emph{Proceedings of the IEEE Conference on Computer Vision and
  Pattern Recognition}, pages 586--595, 2018.

\end{thebibliography}


{\small

}
\end{document}